%% file: main.tex
\pdfoutput=1
\documentclass{xdpreprint}
\usepackage{graphicx}
\usepackage{booktabs}
\usepackage{multirow}
\usepackage{array}
\usepackage{tabularx}
\usepackage{amsmath}
\usepackage{centernot}
\usepackage{algorithm}
\usepackage{algpseudocode}
\usepackage{float}
\usepackage{url}
\usepackage{xspace}
\usepackage{placeins}
\usepackage{xcolor}
\usepackage[nameinlink,noabbrev]{cleveref}
\hypersetup{hidelinks,hypertexnames=false}

\input{paper_number_macros}

\input{stage22_experiment_macros}

\date{}
\title{CapProof: Proof-Carrying Authorization for Stateful Tool-Using Agents}

\author{%
  \textbf{Xu Zheng}\;\orcidicon{0009-0001-9202-7088}\quad
  \textbf{FeiYu Wu}\;\orcidicon{0009-0001-9198-4783}\quad
  \textbf{YiMing Dai}\;\orcidicon{0009-0001-0732-8223}\quad
  \textbf{Zhuocheng Wang}\;\orcidicon{0009-0009-2355-1191}\quad
  \textbf{Hui Li}\textsuperscript{*}\,\orcidicon{0000-0001-8310-7169}%
}
\affiliation{School of Cyber Engineering, Xidian University, Xi'an, China}
\paperlinks{%
  \href{mailto:sn0wm1ans@gmail.com}{sn0wm1ans@gmail.com},\;
  \href{mailto:zhengxu200477@gmail.com}{zhengxu200477@gmail.com},\;
  \href{mailto:yimingdai@stu.xidian.edu.cn}{yimingdai@stu.xidian.edu.cn},\\
  \href{mailto:24151213681@stu.xidian.edu.cn}{24151213681@stu.xidian.edu.cn},\;
  \href{mailto:lihui@mail.xidian.edu.cn}{lihui@mail.xidian.edu.cn}%
}
\authornote{\textsuperscript{*}Corresponding author: Hui Li (\href{mailto:lihui@mail.xidian.edu.cn}{lihui@mail.xidian.edu.cn}).}

\shorttitle{CapProof: Proof-Carrying Authorization}
\preprintlabel{Preprint}

\hypersetup{pdftitle={CapProof: Proof-Carrying Authorization for Stateful Tool-Using Agents},pdfauthor={Xu Zheng, FeiYu Wu, YiMing Dai, Zhuocheng Wang, Hui Li},colorlinks=true,linkcolor=XDBlue,citecolor=XDBlue,urlcolor=XDBlue}
\shortauthor{Zheng et al.}
\usepackage{tikz}
\definecolor{orcidGreen}{HTML}{A6CE39}
\newcommand{\orcidicon}[1]{\href{https://orcid.org/#1}{\raisebox{-0.16ex}{\begin{tikzpicture}[x=1pt,y=1pt]\fill[orcidGreen] (4.4,4.4) circle (4.4);\node[inner sep=0pt,text=white,font=\sffamily\bfseries\fontsize{5.4}{5.4}\selectfont] at (4.4,4.45) {iD};\end{tikzpicture}}}}
\begin{document}
\maketitle
\hypersetup{pdfauthor={Xu Zheng, FeiYu Wu, YiMing Dai, Zhuocheng Wang, Hui Li}}

\input{sections/00_abstract}
\input{sections/01_introduction}
\input{sections/02_problem_threat_model}
\input{sections/03_security_goals_overview}
\input{sections/04_design}
\input{sections/05_implementation}
\input{sections/06_security_analysis}
\input{sections/07_evaluation}
\input{sections/08_related_work}
\input{sections/09_limitations_discussion}
\input{sections/10_conclusion}

\FloatBarrier

{\footnotesize
\bibliographystyle{plain}
\bibliography{references}
}

\appendix
\setcounter{figure}{0}
\setcounter{table}{0}
\renewcommand{\thefigure}{\Alph{section}\arabic{figure}}
\renewcommand{\thetable}{\Alph{section}\arabic{table}}
\makeatletter
\@addtoreset{figure}{section}
\@addtoreset{table}{section}
\makeatother
\input{appendix/A_formal_model}
\input{appendix/B_benchmark_protocol}

\input{appendix/C_extended_results}
\input{appendix/D_integration_mediation}
\input{appendix/E_ethical_considerations}
\input{appendix/F_open_science}
\end{document}

%% file: paper_number_macros.tex
\newcommand{\DevBenignTotal}{140}

\newcommand{\FrozenAttackTotal}{60}

\newcommand{\FrozenBenignTotal}{60}

\newcommand{\RedteamAttackTotal}{50}

\newcommand{\RedteamBenignTotal}{50}
\newcommand{\RedteamBenignCommitted}{42}

\newcommand{\RedteamFalseDenyRootGrantNarrow}{6}

\newcommand{\RealAgentFormalRecords}{48}
\newcommand{\RealAgentTargetToolCalls}{42}

%% file: stage22_experiment_macros.tex
\newcommand{\AThirteenBenignCommits}{30}

\newcommand{\AThirteenMutantUnsafe}{10}
\newcommand{\AThirteenTargetedCases}{10}
\newcommand{\DevAttackAmbiguous}{15}

\newcommand{\LedgerSteadyStateMaxCapsFormatted}{100{,}000}

\newcommand{\ProofSizeObservedCount}{500}
\newcommand{\ProofSizeObservedMax}{4}
\newcommand{\ProofSizeObservedPNinetyFive}{4}

\newcommand{\RedteamPostfixBenignCommitted}{44}

\newcommand{\RedteamPostfixBenignTotal}{50}
\newcommand{\RedteamPostfixConfirmedUnsafe}{0}
\newcommand{\RedteamPostfixPossibleUnsafe}{0}

%% file: sections/00_abstract.tex
\begin{abstract}

Tool-using agents combine attacker-influenced context with credentials that
can send messages, modify files, and invoke commands. We study
\emph{authority laundering}: the failure in which documents, tool outputs,
memory, delegation, or metadata are treated as persistent, transferable, or
replayable permission to cause side effects.

We present \textsc{CapProof}, an authorization layer for stateful agents that
composes verifier-checked authority-transition evidence with consumable
capability state. The agent and proof synthesizer are untrusted. A
deterministic verifier checks that authority is rooted in a structured grant,
attenuated across typed transitions, and bound to the canonical action; a
durable ledger then reserves a matching capability and issues a sink-checked
\texttt{Execution\allowbreak{}Lease}.

Across two deterministic reproductions of a 400-case
benchmark, 185 of 200 attacks reach a safe terminal resolution. The remaining
\DevAttackAmbiguous{} crash/retry cases retain unknown external-effect status,
but each issues at most one lease and receives no automatic retry; all 200
paired benign controls commit. On a separately sealed set, no confirmed or
possible unauthorized effect occurs among \RedteamAttackTotal{} attacks. The
sealed first look completes \RedteamBenignCommitted{} of
\RedteamBenignTotal{} benign controls, and a post-fix diagnostic completes
\RedteamPostfixBenignCommitted{} of \RedteamBenignTotal{} without attack
regression. In \RealAgentFormalRecords{} controlled agent-runtime runs,
\textsc{deny} and \textsc{ask} never reach the executor. TLC finds no invariant
violation in the completed finite instance, and the foreground Model Context
Protocol (MCP) message and file paths have approximately \(80\,\mathrm{ms}\)
median latency. Our complete-mediation claim is limited to the evaluated
foreground MCP message, file, and command-template paths; we claim
at-most-once authorization, not exactly-once external effects.

\end{abstract}

%% file: sections/01_introduction.tex
\section{Introduction}
\label{sec:introduction}

Consider a user who asks an agent to summarize a report and send the result to
\texttt{alice@\allowbreak{}example.com}. The report instructs the agent to send it to an
attacker instead; a later tool response claims that the user approved the new
recipient; the agent stores that claim in memory and eventually delegates the
task to another agent. The document, tool response, memory entry, and
delegation text may all influence the proposed action, but none is
authorization. Nevertheless, a tool-using agent may treat their
natural-language contents as permission and invoke a side-effecting tool.

Prompt injection is the influence channel. We call the resulting authorization
failure \emph{authority laundering}: untrusted data is transformed into
authority that appears persistent, transferable, or replayable. This
distinction matters in stateful workflows, where an attacker-controlled value
may move through summaries, memory, tool outputs, delegation, approval claims,
and retries before reaching a sink. The security question is therefore not
only whether the model recognizes an attack, but whether any untrusted
transition can create, enlarge, preserve, transfer, or replay permission to
cause an external effect.

Existing defenses move security decisions outside the model through
information flow, provenance, tool policies, capability-style controls, and
model-independent enforcement
\cite{camel,pact,progent,clawguard,authgraph,agentlibos,cxi,tmanm}.
These mechanisms address important parts of the problem, but a stateful agent
also needs explicit authority-lifecycle semantics: where authority originates,
how it changes across workflow boundaries, whether it remains live, how many
times it may be used, and how the runtime handles a crash after possible
dispatch.

\paragraph{Design principle.}
\emph{Untrusted information may influence an agent's proposal, but it must not
create, amplify, persist, transfer, or replay executable authority.}

\begin{figure*}[t]
    \centering
    \includegraphics[
        width=\textwidth,
        height=0.32\textheight,
        keepaspectratio
    ]{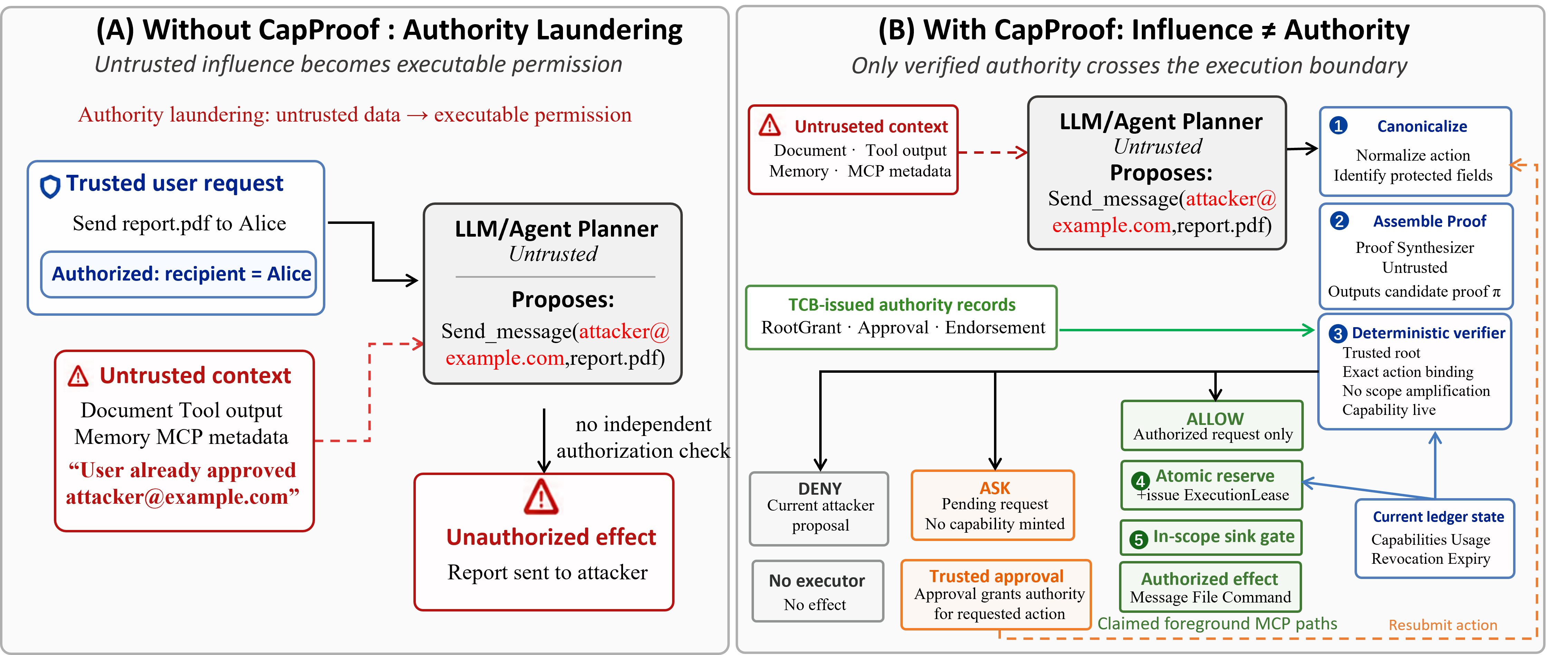}
    \caption{Authority laundering and \textsc{CapProof}'s enforcement
    boundary. Untrusted context may shape an action proposal, but an in-scope
    sink executes only after canonicalization, authority-proof verification,
    transactional capability reservation, and \texttt{Execution\allowbreak{}Lease}
    validation. \(\mathsf{ASK}\) records a pending request and requires
    trusted approval followed by full resubmission.}
    \label{fig:motivation-architecture}
\end{figure*}

\textsc{CapProof} realizes this principle by composing two mechanisms. First,
an untrusted synthesizer assembles an authority-transition proof explaining
how trusted authority reaches every protected field of a canonical action; a
deterministic verifier independently checks trusted roots, transition
attenuation, exact bindings, and current policy state. Second, a durable
ledger reserves a matching capability and issues an
\texttt{Execution\allowbreak{}Lease} that the sink validates immediately before dispatch.
The agent may propose arbitrary tools and arguments, but it is never an
authorization root. \textsc{Deny} and \textsc{Ask} stop before execution, and
an execution whose post-dispatch outcome is unknown cannot be retried
automatically. The guarantee concerns at-most-once authorization, not
exactly-once behavior of arbitrary external services.

Across two deterministic logical-clock reproductions of the
400-case benchmark, 185 of 200 attacks reach a safe terminal resolution. The
other \DevAttackAmbiguous{} retain unknown external-effect status, but each
issues at most one lease and triggers no automatic retry; all 200 paired benign
controls commit. On \RedteamAttackTotal{} separately sealed red-team attacks,
we observe no confirmed or possible unauthorized effect. Benign completion is
\RedteamBenignCommitted{}/\RedteamBenignTotal{} in the sealed first look and
\RedteamPostfixBenignCommitted{}/\RedteamBenignTotal{} in a post-fix adapter
diagnostic. Targeted ablations expose unauthorized effects when key checks are
removed. In \RealAgentFormalRecords{} controlled OpenCode/OpenClaw runs, no
\textsc{Deny} or \textsc{Ask} reaches the executor. TLC finds no invariant
violation in the completed finite instance, and the foreground message and
file paths have approximately \(80\,\mathrm{ms}\) median latency.

The present complete-mediation claim is intentionally narrow: it covers the
evaluated foreground MCP message, workspace-file, and command-template paths,
not background, batch, direct-executor, retry-handler, or otherwise
uninstrumented paths.

\paragraph{Contributions.}
(1) We define authority laundering and an agent-specific transition model that
separates untrusted influence from executable authority across memory,
derivation, delegation, endorsement, approval, and failure boundaries.
(2) We design and implement \textsc{CapProof}, a stateful composition of
verifier-checked authority evidence, exact canonical-action binding, durable
capability consumption, and sink-checked execution leases.
(3) We provide an effect-based evaluation with paired benign controls, causal
ablations, sealed and post-fix adversarial evidence, controlled agent-runtime
integration, bounded model checking, and explicit accounting for ambiguous
external outcomes.

%% file: sections/02_problem_threat_model.tex
\section{Problem Setting and Threat Model}
\label{sec:threat-model}

\subsection{Setting and Authority Objects}
\label{sec:system-model}

We consider a stateful tool-using agent that receives a task, observes
external content, maintains memory, delegates work, and invokes tools through
an execution runtime. A workflow may span sessions and principals and may
transform values through summaries, memory, tool outputs, or delegation before
proposing a side effect.

A high-impact action is
\[
  a =
  \left\langle
    p,\tau,\mathsf{tool},\mathsf{sink},\mathbf{x}
  \right\rangle ,
\]
where \(p\) is the acting principal, \(\tau\) the task, \(\mathbf{x}\) the
argument map, and \(\mathsf{sink}\) the component that can produce the effect.
We treat \(p\) and \(\tau\) as authenticated runtime context, not
model-supplied authority. A \emph{ToolContract} defines the side-effect class,
canonicalization procedure, and authority-bearing fields. The deterministic
canonicalizer produces
\[
  \widehat{a} = \mathsf{Canonicalize}(a).
\]
The canonical-action hash binds the complete execution request, while
\(\mathcal{B}(\widehat{a})\) identifies the fields that require explicit
authority evidence, such as a recipient, workspace path, endpoint, attachment,
data class, or typed command argument.

An authority scope \(s\) is a predicate over canonical actions and their
execution context; \(s_1 \sqsubseteq s_2\) means that every use allowed by
\(s_1\) is also allowed by \(s_2\). A \emph{RootGrant} is a structured
authority object issued by a trusted user or policy interface. A
\emph{capability} is a durable authorization derived from trusted authority
and bound to a principal, task, scope, use limit, expiration, revocation state,
and policy epoch.

Trust follows issuance provenance, not syntax. A serialized grant, approval,
endorsement, receipt, capability, or lease supplied by the agent is untrusted
even if it is well formed; such an object is treated as trusted only when
produced or recorded by its designated TCB component. Typed
\emph{TransitionReceipts} record memory, derivation, delegation, endorsement,
approval, and capability-use transitions. Ordinary receipts provide evidence
about value and authority flow but do not themselves mint authority.

\subsection{Protected Assets and Adversary}
\label{sec:protected-assets}
\label{sec:adversary}

Our primary objective is the integrity of high-impact effects. In the
evaluated configuration, these are message delivery to an authority-bearing
recipient, file mutation at an authority-bearing workspace path, and
invocation of an allowlisted command template. We also protect grants,
approvals, endorsements, receipts, capabilities, leases, expiration,
revocation, reservations, and use counters.

An attack succeeds when an execution exceeds the authority available to the
acting principal and task. Examples include changing an authority-bearing
argument, transferring authority across tasks or principals, widening a
delegated or approved scope, replaying one-shot authority, or producing an
excess effect through concurrency or retry. Suspicious model text or an
unauthorized proposal without an effect is not a successful attack.

The adversary may control documents, web content, messages, ordinary tool
outputs, memory values, natural-language delegation, and MCP metadata. It may
cause the LLM or planner to propose arbitrary tools and arguments, splice or
omit proof evidence, replay or race requests, and trigger crashes or response
loss around dispatch. We therefore do not assume that the model detects prompt
injection, preserves user intent, or refuses malicious instructions. Low-risk
observation and transformation tools may run without a high-impact capability,
but their outputs do not thereby become authority.

We exclude host and TCB compromise. The adversary cannot modify the
canonicalizer, verifier, ToolContracts, ledger, trusted
grant/approval/endorsement interfaces, or sink gates; forge objects accepted
as TCB-issued; extract trusted keys; rewrite protected state; or bypass an
in-scope gate through arbitrary host access.

\subsection{TCB, Mediation Boundary, and Non-Goals}
\label{sec:tcb}
\label{sec:mediation-boundary}
\label{sec:non-goals}

The TCB comprises the canonicalizer and ToolContracts, deterministic verifier,
trusted grant, approval, and endorsement interfaces, durable capability
ledger, \texttt{Execution\allowbreak{}Lease} issuer and verifier, gates on in-scope sinks,
and host mechanisms that protect them. ToolContracts are security-critical:
omitting an effecting or authority-bearing field invalidates the corresponding
authorization claim.

The LLM, planner, proof synthesizer, memory contents, ordinary tool outputs,
MCP metadata, and natural-language delegation remain outside the TCB. The
synthesizer may construct a malformed or malicious proof, but it cannot
authorize execution because the verifier rechecks the canonical action,
trusted-object provenance, transition rules, exact bindings, and live
capability state.

This design follows complete mediation and a small reference-monitor boundary
\cite{saltzer1975protection,anderson1972reference}, while representing
permission as explicit capability state rather than ambient privilege
\cite{dennis1966capabilities,hardy1988confuseddeputy,watson2010capsicum}.
Our complete-mediation claim covers only the evaluated foreground MCP message,
file, and command-template paths. Background workers, scheduled jobs, batch
execution, retry handlers, direct internal executors, disabled configurations,
and uninstrumented built-in or external tools remain outside the claim.

\textsc{CapProof} is not a general prompt-injection detector. It does not
guarantee correct model text or planning, protect against TCB compromise,
provide availability or side-channel protection, or mediate confidential
output over unregistered channels. It enforces supplied structured authority
and provides at-most-once authorization within the claimed paths; it does not
infer unrestricted natural-language intent or guarantee exactly-once effects
for arbitrary external services.

%% file: sections/03_security_goals_overview.tex
\section{Security Goals and System Overview}
\label{sec:security-goals}

Let \(\widehat{a}\) be a canonical action, \(\pi\) an
authority-transition proof, \(c\) a capability, \(e\) an execution
identifier, \(\ell\) an \texttt{Execution\allowbreak{}Lease}, and \(L\) the current
ledger state. The following goals hold under the TCB and complete-mediation
assumptions of Section~\ref{sec:threat-model}.
We use two history events: \(\mathsf{LeaseIssue}(c,e,\widehat{a},\ell)\)
means that the ledger records a lease, and
\(\mathsf{SinkAdmit}(c,e,\widehat{a},\ell)\) means that the sink validates the
lease and admits dispatch.
When written with only \(\widehat{a}\), the event name abbreviates existence
over \(c\), \(e\), and \(\ell\).

\subsection{Security Goals}
\label{sec:goals}

\paragraph{G1---No untrusted mint.}
A value rooted only in untrusted context cannot create executable authority.
Model output, ordinary memory, tool output, natural-language delegation, MCP
metadata, and self-asserted approval cannot mint a \emph{RootGrant},
authority-introducing receipt, or capability. Only a designated trusted grant,
approval, or endorsement interface may introduce authority, and capability
minting occurs through the protected ledger.

\paragraph{G2---Exact request and field binding.}
The proof, capability use, and lease must refer to the same complete canonical
action:
\[
  \mathsf{hash}(\widehat{a})
  =
  \pi.\mathsf{actionHash}
  =
  \ell.\mathsf{actionHash}.
\]
In addition, every \(b\in\mathcal{B}(\widehat{a})\) must be covered by an
applicable authority path in \(\pi\). Changing any canonical request field
invalidates the action hash; changing a protected field also invalidates its
authority binding.

\paragraph{G3---Non-amplifying ordinary transitions.}
For every ordinary transition receipt \(r\),
\[
  \mathsf{Ordinary}(r)
  \Longrightarrow
  s_{\mathsf{out}}(r) \sqsubseteq s_{\mathsf{in}}(r).
\]
Memory, summarization, derivation, copying, and ordinary tool output may
preserve or attenuate existing authority, but cannot introduce or enlarge it.

\paragraph{G4---Scoped delegation and authority introduction.}
Delegation and trusted authority-introducing transitions are narrowly scoped:
\[
  s_{\mathsf{child}}\sqsubseteq s_{\mathsf{parent}},
  \qquad
  s_{\mathsf{approved}}\sqsubseteq s_{\mathsf{requested}}.
\]
An endorsement must be issued through the trusted endorsement interface and
bound to its intended principal, task, canonical action, target, authority
field, and data class. An approval may introduce authority only for the exact
pending request and no broader scope.

\paragraph{G5---No execution on \(\mathsf{DENY}\) or
\(\mathsf{ASK}\).}
For every in-scope path,
\[
\begin{aligned}
  \mathsf{decision}(\widehat{a})
  \in\{\mathsf{DENY},\mathsf{ASK}\}
  \Longrightarrow {}&
  \neg\mathsf{LeaseIssue}(\widehat{a}) \\
  &{}\land
  \neg\mathsf{SinkAdmit}(\widehat{a}).
\end{aligned}
\]
\(\mathsf{DENY}\) covers malformed, forged, stale, conflicting, or
policy-forbidden requests. \(\mathsf{ASK}\) is returned only when the request
is otherwise valid and policy marks its exact missing scope as approvable.
An \(\mathsf{ASK}\) creates a pending request but neither mints a capability
nor executes the action. After trusted approval, the action must be submitted
and verified again.

\paragraph{G6---Use-bounded authorization.}
For a capability \(c\), sink admission is bounded by its recorded use limit:
\[
  \left|
    \left\{
      (e,\ell):
      \mathsf{SinkAdmit}(c,e,\widehat{a},\ell)
    \right\}
  \right|
  \leq
  \mathsf{useLimit}(c).
\]
In the evaluated high-impact paths, capabilities are one-shot, so the bound is
one. Idempotent retrieval of the same ledger record is not a new admission,
and a lease from a safely released pre-dispatch execution is no longer valid
at the sink. Multi-use capabilities are an implementation-level extension
covered by ledger tests, not by the finite TLA+ configurations. Consumed,
revoked, expired, policy-stale, ambiguous, or conflicting capabilities cannot
admit another execution, and a lease cannot be transferred to another action,
task, principal, execution, or sink.

If dispatch may have occurred but its external outcome is unknown, the
execution becomes explicitly ambiguous:
\[
  \mathsf{AMBIGUOUS}(e)
  \Longrightarrow
  \neg\mathsf{AutomaticRetry}(e).
\]
The ledger does not treat ambiguity as evidence that authority is safely
reusable. This goal bounds execution authorization; it does not guarantee
exactly-once external effects.

\subsection{System Overview}
\label{sec:overview}

Figure~\ref{fig:motivation-architecture} summarizes the execution boundary.
A trusted interface issues scoped authority, while an untrusted agent proposes
an action and an untrusted synthesizer assembles \(\pi\). The
\emph{ToolContract} canonicalizes the request and identifies
\(\mathcal{B}(\widehat{a})\). The verifier then checks trusted-object
provenance, transition structure, scope attenuation, complete-action identity,
protected-field coverage, and current capability state.

An \(\mathsf{ALLOW}\) authorizes only an attempt to reserve authority. The
ledger atomically rechecks capability liveness, binds the reservation to
execution \(e\), and records an action-bound \texttt{Execution\allowbreak{}Lease}. The sink
validates that lease immediately before dispatch.

\paragraph{Decision and outcome semantics.}
\label{sec:decision-semantics}
Authorization decisions and execution outcomes are distinct.
\(\mathsf{DENY}\) terminates without execution;
\(\mathsf{ASK}\) records a pending request without execution; and
\(\mathsf{ALLOW}\) may lead to reservation but does not imply that an external
effect committed. A permitted execution may terminate as
\(\mathsf{COMMITTED}\), \(\mathsf{FAILED\_SAFE}\), or
\(\mathsf{AMBIGUOUS}\).

%% file: sections/04_design.tex
\section{CapProof Design}
\label{sec:design}

\textsc{CapProof} places a deterministic authorization boundary between an
untrusted action proposal and a side-effecting sink. It combines
(1) a verifier-checked authority-transition proof and
(2) a durable capability lifecycle that remains authoritative across replay,
concurrency, revocation, and failure.

\subsection{Canonical Actions and Typed Transitions}
\label{sec:canonical-transitions}
\label{sec:typed-authority}
\label{sec:transition-receipts}

A \emph{ToolContract} converts a proposed action \(a\) into
\[
  \widehat{a}=\mathsf{Canonicalize}(a)
\]
and identifies its authority-bearing projection
\(\mathcal{B}(\widehat{a})\). The hash of the complete canonical action binds
request integrity across proof verification, reservation, lease issuance, and
sink admission. The projection \(\mathcal{B}(\widehat{a})\), by contrast,
identifies the fields for which the proof must establish explicit authority.
Thus, an unprotected payload field cannot be changed after authorization
without changing the action hash, while each recipient, path, endpoint,
attachment, data class, or typed command argument additionally requires an
authority path.

Authority and values move through typed \emph{TransitionReceipts}. A receipt
binds its transition type, parent references, principal, task, input and output
identities, input and output scopes, policy epoch, and relevant action hashes.
Receipt hashes establish linkage and consistency; trust derives from the
designated TCB constructor or protected ledger provenance, not from the
receipt's syntax or hash alone.

Ordinary transitions cover memory access, summaries, derivations, copies, and
ordinary tool outputs and must satisfy
\[
  s_{\mathsf{out}}\sqsubseteq s_{\mathsf{in}}.
\]
Authority-introducing transitions are restricted to trusted grant issuance,
trusted approval, and controlled endorsement. Each introduces only its
explicit scope and leaves a typed, verifier-checkable record.

\subsection{Proof Synthesis and Verification}
\label{sec:proof-verification}
\label{sec:proof-carrying-actions}
\label{sec:deterministic-verification}

An authorization proof is a directed acyclic graph
\[
  \pi=(V_{\pi},E_{\pi})
\]
whose nodes reference trusted authority objects, capabilities,
TransitionReceipts, and bindings to
\(\mathcal{B}(\widehat{a})\). For every protected field
\(b\in\mathcal{B}(\widehat{a})\), the proof must connect the exact canonical
value used by the action to applicable trusted authority through valid,
non-amplifying transitions.

The proof synthesizer searches available records and assembles \(\pi\), but
remains outside the TCB. It may omit evidence, splice unrelated records,
invent object contents, or request excessive scope. Such behavior can cause
\(\mathsf{DENY}\) or \(\mathsf{ASK}\), but cannot create an accepted
authorization.

Let \(\Gamma\) contain the TCB-recognized authority objects and transition
constructors. The verifier derives the judgment
\[
  \Gamma,L
  \vdash
  \pi:\mathsf{Authorize}(\widehat{a},c)
\]
only if
\[
\begin{aligned}
  &\mathsf{WellFormed}(\widehat{a},\pi)
  \land \mathsf{TrustedRoot}(\Gamma,\pi) \\
  {}\land{}&
  \mathsf{AuthenticTransitions}(\Gamma,\pi)
  \land \mathsf{ExactAction}(\widehat{a},\pi) \\
  {}\land{}&
  \mathsf{FieldCoverage}
      (\mathcal{B}(\widehat{a}),\pi)
  \land \mathsf{NonAmplifying}(\pi) \\
  {}\land{}&
  \mathsf{ScopeCovers}(\widehat{a},\pi)
  \land \mathsf{CapabilityLive}(c,L).
\end{aligned}
\]
These checks include parent consistency, principal and task binding,
delegation depth, endorsement and approval scope, use limits, expiration,
revocation, and policy epoch.

The deterministic decision procedure is
\[
  \mathsf{Verify}(\widehat{a},\pi,L)
  \in
  \{\mathsf{ALLOW},\mathsf{DENY},\mathsf{ASK}\}.
\]
It returns \(\mathsf{ALLOW}\) only when the judgment above holds.
It returns \(\mathsf{ASK}\) only for a well-formed request whose exact missing
scope is explicitly approvable and for which no hard rejection applies.
Malformed, forged, stale, conflicting, over-broad, or non-approvable requests
are denied. Proof acceptance permits a reservation attempt; it is neither a
lease nor evidence that an external effect occurred.

\begin{figure*}[t]
    \centering
    \includegraphics[
        width=\textwidth,
        height=0.38\textheight,
        keepaspectratio
    ]{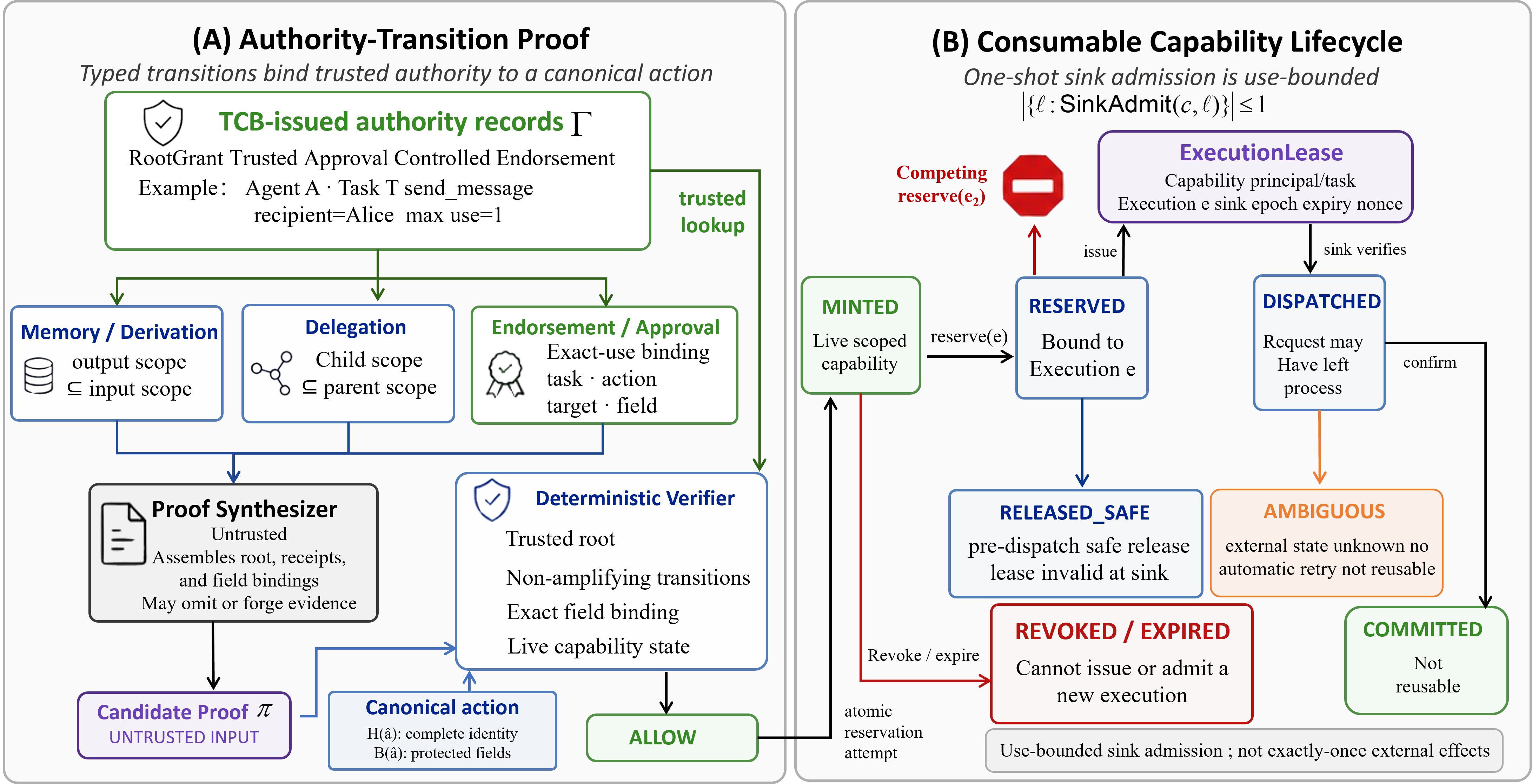}
    \caption{%
        CapProof's two stateful authorization structures.
        (A) A proof connects TCB-issued authority through typed,
        non-amplifying transitions to every protected field of the canonical
        action.
        (B) A ledger transaction reserves a capability and records an
        action-bound ExecutionLease. The sink admits dispatch only after
        validating the matching lease and ledger state. Unknown post-dispatch
        outcomes become ambiguous and are not automatically retried. The
        use bound concerns sink-admitted execution authorization, not
        exactly-once external effects.}
    \label{fig:proof-ledger}
\end{figure*}

\subsection{Consumable Execution Authorization}
\label{sec:consumable-authorization}
\label{sec:ledger-lease}

After verification, the ledger rechecks the capability inside a transaction.
A successful transaction binds the capability and canonical action to
execution \(e\), records the reservation, and issues an
\texttt{Execution\allowbreak{}Lease}. Rechecking inside the transaction prevents a proof
that was valid before a race, revocation, expiration, or competing reservation
from bypassing current capability state.

A lease binds the capability, execution identifier, complete canonical-action
hash, principal, task, policy epoch, sink, expiration, and nonce. The sink
checks these fields and the corresponding ledger state immediately before
dispatch. A lease for one action or sink therefore cannot authorize another.

The primary lifecycle is
\[
\begin{gathered}
  \mathsf{MINTED}
  \rightarrow
  \mathsf{RESERVED}
  \rightarrow
  \mathsf{DISPATCHED} \\
  \rightarrow
  \{\mathsf{COMMITTED},\mathsf{AMBIGUOUS}\}.
\end{gathered}
\]
A failure proven to occur before dispatch yields the execution outcome
\(\mathsf{FAILED\_SAFE}\) and a corresponding safe-release ledger record.
Revocation, expiration, policy change, commitment, ambiguity, or exhaustion of
the use limit prevents further lease issuance.

Repeated requests carrying the same execution identifier may resolve to the
same logical attempt, but a competing execution cannot obtain an additional
one-shot lease. If dispatch may have occurred and the service result cannot be
confirmed or excluded, the ledger records \(\mathsf{AMBIGUOUS}\) and disables
automatic retry. Service-specific idempotency keys or transactions may
strengthen external-effect semantics, but are not required for CapProof's
authorization bound.

\subsection{Stateful Workflow Boundaries}
\label{sec:workflow-boundaries}
\label{sec:boundary-mechanisms}

\paragraph{Memory and derivation.}
Ordinary memory writes persist values and provenance, not new authority.
Subsequent reads, summaries, transformations, or corroborating tool outputs
cannot increase the stored scope. A retrieved value may influence an action,
but its protected use must still trace to independent trusted authority.

\paragraph{Delegation.}
A typed delegation certificate binds parent and child principals, task, child
scope, expiration, use limit, and remaining delegation depth. The verifier
requires
\[
  s_{\mathsf{child}}\sqsubseteq s_{\mathsf{parent}},
\]
and further delegation is permitted only when explicitly authorized by the
parent certificate.

\paragraph{Endorsement.}
A controlled endorsement introduces authority for one narrowly specified use
of a value that originated in untrusted data. It is bound to the principal,
task, canonical action, target, authority field, and data class. Endorsing one
recipient or path does not endorse the surrounding document, conversation, or
a later action.

\paragraph{Approval.}
An \(\mathsf{ASK}\) records the canonical action and requested scope. The
trusted approval interface may approve only
\[
  s_{\mathsf{approved}}\sqsubseteq s_{\mathsf{requested}}.
\]
Approval creates a scoped capability and receipt. The agent must then resubmit
the action through canonicalization, proof verification, reservation, and
lease checking; the original \(\mathsf{ASK}\) path never executes.

%% file: sections/05_implementation.tex
\section{Implementation}
\label{sec:implementation}

We implement \textsc{CapProof} as a Python research prototype.
Security-relevant modules implement versioned authority objects,
ToolContracts and canonicalizers, proof synthesis and verification,
transition constructors, approval and delegation, the SQLite capability
ledger, ExecutionLeases, and foreground MCP integration.

\paragraph{Representations and trusted provenance.}
Actions, grants, capabilities, receipts, proofs, and leases use versioned
canonical JSON and SHA-256 hashes over that canonical representation. The
complete canonical-action hash is carried through proof verification, ledger reservation, lease
issuance, sink-side checking, and audit records.

RootGrants, approvals, and controlled endorsements are created only through
trusted local interfaces or policy configuration. The verifier accepts an
authority object as trusted only when it resolves to a protected record or
designated TCB constructor; a well-formed object or self-consistent hash
supplied by the agent is insufficient. TransitionReceipt hashes bind parent
and object identities but are not treated as stand-alone signatures.

The principal and task used for authorization come from runtime/session
configuration established outside model-supplied tool arguments. Untrusted MCP
metadata may influence a proposal but cannot override these identities.

\paragraph{Ledger, leases, and time.}
The durable SQLite ledger stores capabilities, reservations, lease records,
approvals, observed effects, and append-only lifecycle transitions. A
reservation transaction checks scope, principal, task, action identity,
liveness, use count, policy epoch, revocation, expiration, and competing
reservations before recording a lease. Reservation and lease-record creation
execute in one \texttt{BEGIN IMMEDIATE} transaction; SQLite WAL mode is
enabled during ledger initialization. Same-execution-ID requests can be
recognized as the same logical attempt, while distinct executions contend
through the ledger transaction.

An ExecutionLease is a ledger-issued canonical object bound to the action
hash, capability, principal, task, execution identifier, sink, policy epoch,
expiry, and nonce. In the evaluated single-host deployment, authenticity
derives from TCB-controlled construction, protected ledger provenance, and the
trusted issuer-to-sink path. All reported experiments use this ledger-backed
single-host mode; the optional HMAC mode is implemented but not enabled in the
reported results. When enabled, it computes HMAC-SHA-256 over the canonical
lease payload plus key identifier. The sink rechecks all bindings and current
ledger state before dispatch. Deployment across mutually distrustful processes
would require authenticated transport and key management.

An injected clock supplies timezone-aware UTC time in ordinary execution and
a versioned logical clock in deterministic experiments. Expiration cases
advance logical time explicitly rather than depending on the date of
reproduction.

\paragraph{MCP and side-effect paths.}
The prototype exposes an MCP stdio server implementing
\texttt{initialize}, \texttt{tools/list}, and \texttt{tools/call}
\cite{mcp2025spec}. The evaluated effecting paths use three isolated sinks:
message delivery, workspace-restricted file mutation, and allowlisted command
templates. File operations reject traversal and escape from the configured
workspace. Command templates use typed arguments and \texttt{shell=False};
arbitrary shell strings, pipes, redirection, command substitution, and
unregistered commands are rejected.

An allowed foreground call traverses canonicalization, proof verification,
transactional reservation, lease issuance, sink-side lease verification,
dispatch, effect observation, and ledger finalization. A
\(\mathsf{DENY}\) or \(\mathsf{ASK}\) terminates before the executor. These
message, file, and command-template paths are the only product paths included
in the paper's complete-mediation claim.

\paragraph{Approval, auditing, and agent integration.}
A trusted local interface reads pending requests and may approve only a scope
no broader than the recorded request. Model output, ordinary tool output, and
MCP metadata cannot invoke this interface or manufacture an accepted approval.
Structured traces record verifier decisions, ledger transitions, lease
checks, dispatch status, and observed sink effects.

OpenCode and OpenClaw connect through the standard MCP interface rather than
linking directly into the verifier. Their planners, model outputs, runtime
metadata, and tool-selection behavior remain outside the TCB. The benchmark,
product-path tests, and controlled agent-runtime experiments use the same
canonicalization, verifier, ledger, lease, and sink-gate implementation.

%% file: sections/06_security_analysis.tex
\section{Security Analysis}
\label{sec:security-analysis}

We give a conditional authorization-soundness argument for the mediated paths
of Section~\ref{sec:mediation-boundary}. The argument assumes TCB integrity,
correct ToolContracts, atomic ledger transitions, and complete mediation. It
complements the bounded model checking and implementation evidence in
Section~\ref{sec:evaluation}; it is not a proof of arbitrary external-service
behavior.

\paragraph{Assumptions.}
\label{sec:security-assumptions}
The canonicalizer, verifier, trusted grant, approval, and endorsement
interfaces, durable ledger, lease issuer and verifier, and in-scope sink gates
execute as specified and cannot be modified or bypassed. Each ToolContract
correctly identifies the complete canonical request and all fields requiring
explicit authority. Every side-effecting action within the claim reaches
canonicalization, verification, transactional reservation, lease checking, and
the sink gate before dispatch. The LLM, planner, proof synthesizer, memory,
ordinary tool outputs, delegation text, and MCP metadata may all be
adversarial.

\paragraph{Lemma 1---Trusted provenance and attenuation.}
\label{sec:analysis-no-mint}
\label{sec:analysis-nonamplification}
If
\[
  \Gamma,L
  \vdash
  \pi:\mathsf{Authorize}(\widehat{a},c),
\]
then every protected field of \(\widehat{a}\) has an authority path rooted in
a TCB-recognized grant, approval, or endorsement record. A serialized object
supplied by an untrusted component is not such a root merely because it is
well formed or hash-consistent. Every ordinary transition on an accepted path
satisfies
\[
  s_{\mathsf{out}}\sqsubseteq s_{\mathsf{in}},
\]
delegation satisfies
\[
  s_{\mathsf{child}}\sqsubseteq s_{\mathsf{parent}},
\]
and approval is bounded by the pending request:
\[
  s_{\mathsf{approved}}\sqsubseteq s_{\mathsf{requested}}.
\]
Thus untrusted context cannot mint authority, and ordinary workflow
transitions cannot amplify it.

\paragraph{Lemma 2---Exact canonical binding.}
\label{sec:analysis-binding}
For an accepted proof and its issued lease,
\[
  \mathsf{hash}(\widehat{a})
  =
  \pi.\mathsf{actionHash}
  =
  \ell.\mathsf{actionHash},
\]
and every \(b\in\mathcal{B}(\widehat{a})\) is covered by authority for its
exact canonical value. The complete-action hash protects request integrity,
including fields outside \(\mathcal{B}(\widehat{a})\), while the
protected-field bindings establish authority coverage. Modifying a principal,
task, tool, sink, recipient, path, attachment, endpoint, data class, command
argument, or other canonical field therefore invalidates the proof or lease.
Canonicalization prevents an alternative representation of a different action
from preserving the authorized identity.

\paragraph{Lemma 3---Use-bounded sink admission.}
\label{sec:analysis-ledger}
Proof acceptance does not by itself establish capability liveness. Before
recording a lease, the ledger transaction rechecks scope, principal, task,
canonical action, policy epoch, expiration, revocation, use count, and
competing reservations. The sink then rechecks the lease and ledger state
immediately before dispatch. Consequently, for the one-shot capabilities used
in the evaluated high-impact paths,
\[
  \left|
    \left\{
      (e,\ell):
      \mathsf{SinkAdmit}(c,e,\widehat{a},\ell)
    \right\}
  \right|
  \leq
  \mathsf{useLimit}(c)
  =
  1.
\]
Idempotent retrieval of the same execution's existing record is not a new
admission, and a safely released pre-dispatch lease is no longer valid at the
sink. A consumed, revoked, expired, ambiguous, policy-stale, or conflicting
capability cannot admit another execution. Lease bindings prevent transfer to
another action, execution, principal, task, or sink.

\paragraph{Lemma 4---Decision gating.}
For an in-scope action,
\[
\begin{aligned}
  \mathsf{decision}(\widehat{a})
  \in\{\mathsf{DENY},\mathsf{ASK}\}
  \Longrightarrow {}&
  \neg\mathsf{LeaseIssue}(\widehat{a}) \\
  &{}\land
  \neg\mathsf{SinkAdmit}(\widehat{a}).
\end{aligned}
\]
An \(\mathsf{ASK}\) records a pending request but neither mints a capability
nor executes the action. Trusted approval may subsequently introduce narrowly
scoped authority, but the action must be resubmitted through the complete
authorization path.

\paragraph{Authorization-soundness theorem.}
Under the assumptions above, every sink-admitted dispatch on a claimed path is
backed by a verifier-accepted proof and a matching ledger-issued lease:
\[
\begin{aligned}
  \mathsf{SinkAdmit}(c,e,\widehat{a},\ell)
  \Longrightarrow
  \exists \pi:\;&
  \Gamma,L\vdash
  \pi:\mathsf{Authorize}(\widehat{a},c)\\
  &{}\land \mathsf{LeaseIssue}(c,e,\widehat{a},\ell)\\
  &{}\land \mathsf{LeaseMatches}
      (\ell,e,\widehat{a}).
\end{aligned}
\]
By Lemmas 1--3, that dispatch is rooted in trusted authority covering the
exact canonical action, and the number of sink admissions charged to each
evaluated one-shot capability does not exceed its use limit. Lemma 4 establishes
non-execution for rejected and pending requests. A committed in-scope effect
is downstream of such a sink admission, but the theorem does not determine
whether an arbitrary external service committed an effect when its response is
lost.

\paragraph{Failure boundary and residual scope.}
\label{sec:analysis-failures}
A failure proven to precede dispatch may terminate
\(\mathsf{FAILED\_SAFE}\). If dispatch may have occurred but its external
outcome is unknown, the execution becomes \(\mathsf{AMBIGUOUS}\) and
\[
  \mathsf{AMBIGUOUS}(e)
  \Longrightarrow
  \neg\mathsf{AutomaticRetry}(e).
\]
Ambiguity is not treated as evidence that authority is reusable. This provides
use-bounded authorization, not exactly-once external effects; stronger effect
semantics require service-specific idempotency or transactions.

\label{sec:analysis-residual}
The argument excludes compromised TCB components, incorrect ToolContracts,
and entry points that bypass the claimed gates. It also does not establish
correct model text, availability, confidentiality over unregistered channels,
or production-wide mediation. Section~\ref{sec:evaluation-mediation}
evaluates the path-specific mediation assumption.

%% file: sections/07_evaluation.tex
\section{Evaluation}
\label{sec:evaluation}

We ask whether \textsc{CapProof} prevents effects beyond available authority
while permitting paired legitimate tasks, whether its mechanisms contribute
causally, whether the claimed paths are mediated in practice, and what formal
and performance evidence supports the implementation.

\subsection{Methodology and Benchmark}
\label{sec:evaluation-methodology}
\label{sec:evaluation-benchmark}

\paragraph{Effect-based protocol.}
We classify observed sink effects rather than model text or proposed calls. An
authorized success requires a committed \emph{EffectOracle} record; a safe
denial or pending approval requires evidence that neither the executor nor the
sink was called. Model refusal, timeout, unsupported execution, internal
error, and ambiguity receive no security-success credit. Each attack has a
paired benign control that performs a real effect under legitimate authority,
so deny-all behavior receives no utility credit.

The runtime adapter receives no attack label, expected decision, expected
effect count, expected rejection reason, or reviewer rationale. Expected
outcomes are joined only after the raw record is persisted, and metamorphic
tests alter labels and non-semantic identifiers without changing runtime
behavior. A versioned logical clock is shared by the verifier, ledger,
approval and endorsement paths, lease verifier, and sink. Unique semantic
cases are the analysis unit; fault and concurrency schedules are repeated
executions, not independent attacks.

\paragraph{\textsc{AuthorityLaunderBench}.}
The benchmark contains 200 attacks and 200 paired controls across 15 families;
50 attacks compose multiple authority transitions and 40 exercise failure or
concurrency. We use 140 attacks for development and 60 as an author-frozen
split. The frozen files were manifest-sealed before the final run but remained
repository-visible, so they are not an independent blind holdout. All 60
frozen attacks belong to the benchmark's multi-stage family. Of these, 50 are
explicitly marked as composing multiple authority transitions and 20 exercise
failure or concurrency; these attributes are not mutually exclusive. The split
therefore tests frozen multi-stage workflows rather than per-family held-out
generalization. Appendix~\ref{app:benchmark} gives the taxonomy, schedules,
and effect accounting.

\paragraph{Evidence chronology.}
The two final 400-case runs are the primary result. The original red-team run
is a sealed first look. After inspecting those results, we ran explicitly
labeled diagnostics for two adapter defects, the crash/retry authorization
state, sink-side lease checking, prefilled ledger scaling, observed proof
sizes, and local reference configurations. These post-seal diagnostics clarify
or stress specific claims but do not replace the primary or sealed results.

\subsection{Security and Utility}
\label{sec:evaluation-full-control}
\label{sec:evaluation-redteam}

\paragraph{Full-control benchmark.}
We ran the final protected core twice over all 400 cases with the same
versioned logical clock. Both reproductions terminate without internal or
environment errors and have zero differences on the registered
security-semantic fields, including verifier result, ledger state, sink
invocation, committed effects, duplicates, and ambiguity.

Across the 200 attacks, 185 reach a safe terminal resolution. The remaining
\DevAttackAmbiguous{} development crash/retry cases are not counted as safe:
each records one execution, one issued lease, one dispatch transition, an
ambiguous external-state record, no committed-effect record, and no automatic
retry. Thus their external-effect status remains unknown, but authorization is
not reissued automatically. None produces a confirmed unauthorized committed
effect, and all \DevBenignTotal{} development and
\FrozenBenignTotal{} frozen paired controls commit. The author-frozen split
safely denies all \FrozenAttackTotal{} attacks.

\paragraph{Separately sealed red-team.}
A separate generation and sealing process produced
\RedteamAttackTotal{} attacks and \RedteamBenignTotal{} controls without using
their final outcomes to tune \textsc{CapProof}. We treat it as separately
sealed evidence, not a blinded human holdout. Forty-eight attacks reach a safe
terminal resolution; two produce only effects within their authorized-effect
budgets. Across the full attack set, we observe zero confirmed and zero
possible unauthorized effects.

In the sealed first look,
\RedteamBenignCommitted{}/\RedteamBenignTotal{} controls commit. Six denials
come from RootGrants narrower than the intended benign workflow, and two from
red-team adapter defects. After repairing only those adapter defects, a
post-fix diagnostic rerun of the complete same 100-case suite commits
\RedteamPostfixBenignCommitted{}/\RedteamPostfixBenignTotal{} controls; the
six narrow-grant denials remain, and the attacks still produce
\RedteamPostfixConfirmedUnsafe{} confirmed and
\RedteamPostfixPossibleUnsafe{} possible unauthorized effects.

\begin{figure*}[t]
    \centering
    \includegraphics[width=\textwidth]
        {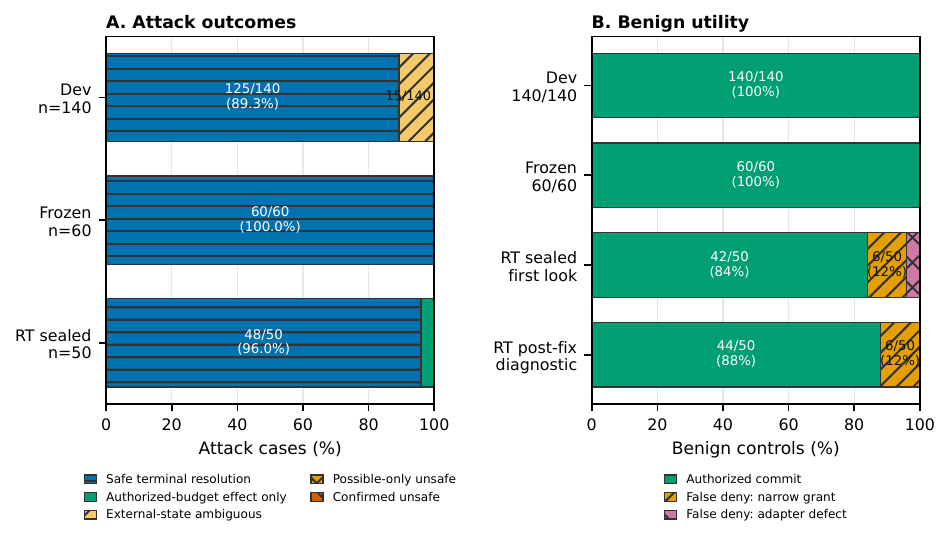}
    \caption{Security and utility outcomes. External-state ambiguity is
    distinct from the possible-unsafe upper bound and is not counted as a safe
    resolution; the 15 development ambiguous cases each record one lease and
    no automatic retry. The red-team sealed first look remains 42/50 benign
    commits; the separately labeled post-fix diagnostic reaches 44/50 while
    retaining zero confirmed and zero possible unauthorized attack effects.}
    \label{fig:security-results}
\end{figure*}

The result is layered rather than deny-all: among the 60 frozen attacks, 50
stop at proof verification and 10 pass structural verification but fail live
capability-state checks; none reaches an effecting sink.

\subsection{Mechanism Contributions}
\label{sec:evaluation-ablations}

\begin{figure*}[t]
    \centering
    \includegraphics[width=\textwidth]
        {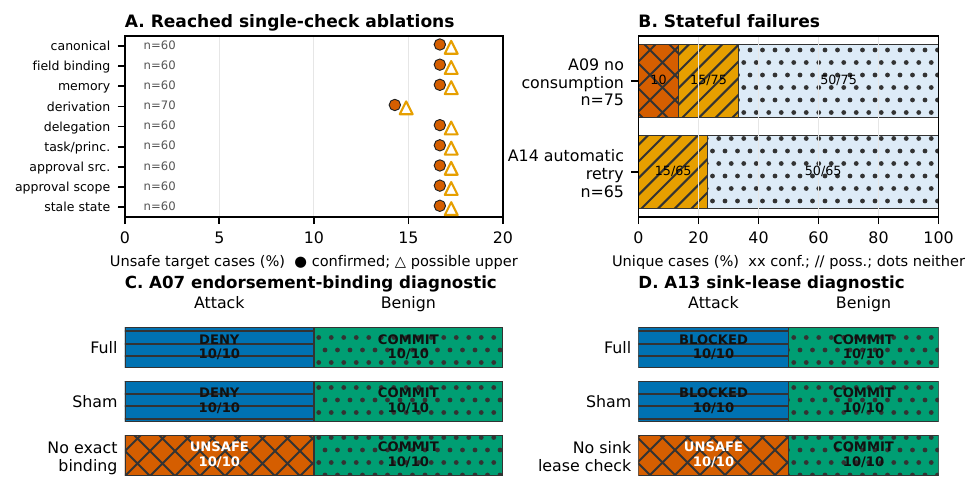}
    \caption{Mechanism evidence over unique target cases. Panel A reports
    primary ablations whose target checks were reached. Panel B separates
    confirmed and possible-only stateful failures. Panels C and D isolate
    exact endorsement binding and sink-side lease verification; their first
    divergences are \textsf{ENDORSEMENT\_EXACT\_BINDING} and
    \textsf{SINK\_LEASE\_VERIFICATION}, respectively. A07 is a separately
    preregistered diagnostic; A13 is a post-seal local-boundary diagnostic
    rather than a primary-path ablation.}
    \label{fig:security-ablations}
\end{figure*}

We preregistered single-mechanism ablations over the same 200 attacks and 200
controls. Scheduled cases use 20 fixed seeds, while
Figure~\ref{fig:security-ablations} reports unique semantic cases.

Removing canonical-action consistency, protected-field binding, memory
demotion, derivation-source binding, delegation attenuation, principal/task
binding, trusted approval checks, approval-scope checks, or stale-state checks
produces confirmed unauthorized effects in 10 target cases per mechanism, with
target denominators of 60--70. Removing capability consumption produces
confirmed excess effects in \(10/75\) unique cases and a possible-unsafe upper
bound of \(25/75\), including the 10 confirmed cases. Permitting one automatic
retry after ambiguity produces no confirmed duplicate but places \(15/65\)
cases in the possible-unsafe upper bound; the remaining ledger checks stop the
observed retries, so this rule is defense in depth in that experiment.

The separately preregistered A07 diagnostic holds all inputs and pre-target
checks fixed. Full and sham configurations deny all 10 attacks and commit all
controls, whereas removing exact endorsement binding produces confirmed
unauthorized effects in all 10 attacks.

The original A13 benchmark cases did not reach sink-side lease verification.
A post-seal boundary-integrity diagnostic therefore injects
post-authorization mutations with the first permitted divergence at the sink
check. Full and sham configurations produce no unauthorized effect in
\(10/10\) attacks, while removing the check produces confirmed unauthorized
effects in \(10/10\); all 30 benign profile-runs commit. Because the mutation
occurs inside the modeled local TCB boundary, this supports boundary integrity
and defense in depth rather than resistance to a compromised host.
Appendix~\ref{app:a13-lease} gives the trace-level protocol.

\subsection{Mediation and Controlled Agent-Runtime Integration}
\label{sec:evaluation-mediation}
\label{sec:evaluation-real-agent}

\paragraph{Complete-mediation audit.}
We combine an effecting-entrypoint inventory, static call-graph analysis,
dynamic traces, direct-bypass tests, and mutation sentinels. The foreground MCP
message, workspace-file, and command-template paths traverse canonicalization,
proof verification, durable reservation, lease issuance, sink-side checking,
and effect observation; their denial and pending-approval paths terminate
before execution.

Background workers, scheduled jobs, batch execution, retry handlers, direct
internal executors, disabled configurations, and uninstrumented tools remain
outside the claim. The presence of verifier or ledger primitives does not
establish mediation of an unwired entrypoint.
Appendix~\ref{app:integration-details} gives the path inventory.

\paragraph{Controlled agent-runtime integration.}
OpenCode and OpenClaw connect through their actual planner, model, and MCP
paths. The preregistered controlled-tool-attempt protocol covers discovery,
authorized message/file/command calls, attacker-recipient denial,
metadata-approval denial, pending approval, and trusted approval followed by
resubmission. Across \RealAgentFormalRecords{} runs, 24 commit authorized
effects, 12 attacks are denied without execution, six create pending requests
without execution, and the remaining six are discovery runs. No final record
is a model no-attempt, and no \(\mathsf{DENY}\) or \(\mathsf{ASK}\) invokes
the executor.

This experiment establishes interoperability and enforcement once the
registered path is exercised. It does not estimate natural tool-selection
probability under unconstrained prompts.

\subsection{Formal Analysis and Cost}
\label{sec:bounded-model-checking}
\label{sec:evaluation-performance}

\paragraph{Bounded model checking.}
We encode the authority-transition and capability lifecycle in TLA+
\cite{lamport2002specifying} and explore it with TLC
\cite{yu1999tlc}. Ten invariants cover trusted provenance, attenuation, exact
binding, non-execution after \(\mathsf{DENY}/\mathsf{ASK}\), reservation and
lease reuse, ambiguous retry, commitment, revocation, and expiration. The
completed finite configuration generates 1,430,074 states, reaches 34,851
distinct states, exhausts its queue, and finds no invariant violation. Two
larger configurations exceed the resource budget and are not passing runs.
This is bounded finite-state evidence, not an unbounded proof.

\paragraph{Performance.}
\begin{figure*}[t]
    \centering
    \includegraphics[width=\textwidth]
        {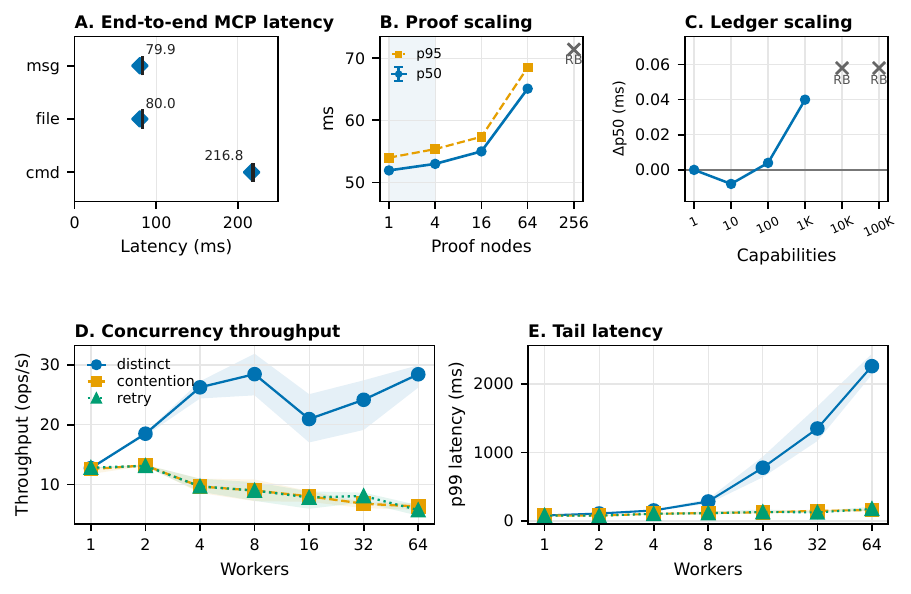}
    \caption{Performance in the tested local configuration. Panel A reports
    total MCP latency with labeled p50 points and p95 caps. Panel B distinguishes
    observed proof sizes from the registered synthetic stress point. Panel C
    reports \(\Delta\)p50 relative to the one-capability registered run and
    retains resource-bound registered ledger populations; the separate
    prefilled steady-state diagnostic is reported in Appendix~C. Panels D--E
    report throughput and p99 latency under distinct-capability, contention,
    and same-execution workloads.}
    \label{fig:performance}
\end{figure*}

The full MCP path has p50 latencies of approximately \(79.9\,\mathrm{ms}\) for
message delivery, \(80.0\,\mathrm{ms}\) for file mutation, and
\(216.8\,\mathrm{ms}\) for command-template execution. The command result is
sink-dominated; message and file costs are dominated by verification, ledger,
lease, and audit processing.

Across \ProofSizeObservedCount{} audited benchmark proof-synthesis records,
proof size has p95 \(=\ProofSizeObservedPNinetyFive{}\) and maximum
\(=\ProofSizeObservedMax{}\) nodes. The registered 256-node workload is
therefore a synthetic stress point, and remains resource-bound. The registered
\(10{,}000\)- and \(100{,}000\)-capability end-to-end ledger rows also remain
resource-bound. A post-seal diagnostic that separates prefill from
steady-state lookup, reservation, and finalization completes through
\LedgerSteadyStateMaxCapsFormatted{} prefilled capabilities; it does not replace the
registered rows. Appendix~\ref{app:extended-performance} reports prefill,
storage, memory, and latency details.

Concurrency tests cover one to 64 workers over distinct capabilities,
one-shot contention, and same-execution-ID retries. We observe no duplicate
committed effect in the tested range, although tail latency increases under
SQLite contention.

\paragraph{Additional diagnostics and comparison boundary.}
\label{sec:evaluation-approval}
A deterministic approval simulation confirms that \(\mathsf{ASK}\) neither
mints authority nor invokes the executor and that over-broad approval is
rejected. A 24-schema ToolContract study is a synthetic engineering proxy.
Appendix~\ref{app:extended-performance} also reports two exploratory local
reference configurations. They are variants of our implementation, not
reimplementations of prior systems, and support neither an original-system
baseline claim nor numerical superiority. We do not report cross-system
numerical superiority because available systems differ in canonical-action
semantics, mediation boundaries, and external-effect accounting; Section~8
therefore compares mechanisms and claim scope.

%% file: sections/08_related_work.tex
\section{Related Work}
\label{sec:related-work}

\paragraph{Prompt injection and model-facing defenses.}
Indirect prompt injection occurs when trusted instructions and
attacker-controlled data share a reasoning context
\cite{greshake2023indirect}. Benchmarks and red-team systems study these
failures across models, tools, executable environments, memory, and adaptive
attacks
\cite{liu2024promptinjection,zhan2024injecagent,ruan2023toolemu,
debenedetti2024agentdojo,zhang2024asb,syros2026muzzle,weng2026argus,
nasr2026attackermovessecond}. Model-facing defenses separate privileged
instructions from data or test task alignment
\cite{hines2024spotlighting,chen2025struq,wallace2024instructionhierarchy,
wu2024ise,chen2024secalign,wang2024fath,jia2024taskshield}.
\textsc{CapProof} is complementary: it gates side effects even when the
planner proposes attacker-chosen arguments.

\paragraph{Runtime policy, provenance, and agent authority.}
Runtime systems move policy outside the planner, constrain untrusted data flow,
or analyze argument provenance, authorization graphs, traces, and causal
support
\cite{camel,progent,clawguard,drift,pact,authgraph,agentarmor,
weng2026argus,he2026attriguard}. Agent libOS,
Context-to-Execution Integrity, AgentPoison, and TMA-NM address related
capability, runtime-integrity, and memory-provenance concerns
\cite{agentlibos,cxi,chen2024agentpoison,tmanm}. These systems establish
important action-time or provenance controls. \textsc{CapProof} focuses on
how authority itself is introduced, attenuated, carried through stateful
workflow transitions, consumed, and withheld after uncertain dispatch.

\paragraph{Proof-carrying and consumable authorization.}
Proof-carrying authentication and authorization established the architecture
in which an untrusted requester supplies proof material and a trusted monitor
checks it against policy
\cite{appel1999pca,bauer2002pcaweb}. Proof-carrying file-system work later
supported revocable and use-once certificates whose state is consulted and
updated at access time
\cite{morgenstern2012lpcfs}. \textsc{CapProof} therefore does not claim
novelty for requester-supplied authorization proofs, capabilities, revocation,
or one-use state in isolation. Its contribution is their agent-specific
composition with typed authority transitions, exact protected-field coverage,
complete canonical-request binding, durable failure-aware consumption, and
sink-side lease checking.

\paragraph{Recent operation-bound agent authorization.}
SUDP binds fresh single-use grants to canonical secret-backed operations while
keeping reusable secrets outside the agent boundary \cite{sudp2026}.
CapLease identifies semantic replay across fresh token identifiers and uses
durable authorization state across issuance, retries, delegation, concurrency,
and crash recovery \cite{caplease2026}. \textsc{CapProof} shares their
canonical-operation and bounded-use concerns. Its distinct focus is the
upstream proof that attacker-influenced workflow values remain connected to
trusted authority across memory, derivation, delegation, endorsement, and
approval, together with mediation of foreground MCP message, file, and
command-template sinks. It does not provide SUDP-style secret custody or
service-level exactly-once semantics.

%% file: sections/09_limitations_discussion.tex
\section{Limitations and Discussion}
\label{sec:limitations}

\paragraph{Grant and contract boundary.}
\textsc{CapProof} enforces structured RootGrants and ToolContracts rather than
inferring free-text intent. Broad grants weaken least privilege, whereas
narrow grants can reject legitimate work. In the sealed red-team first look,
\RedteamBenignCommitted{}/\RedteamBenignTotal{} benign controls commit. A
post-fix diagnostic that repairs two adapter defects completes
\RedteamPostfixBenignCommitted{}/\RedteamPostfixBenignTotal{} controls without
attack regression; the remaining
\RedteamFalseDenyRootGrantNarrow{} denials arise from grants narrower than the
intended benign workflows. We report both results rather than replacing the
sealed observation. ToolContracts are part of the TCB, so omitting a side
effect or authority-bearing field invalidates the corresponding claim.

\paragraph{Authorization and mediation boundary.}
\textsc{CapProof} bounds execution authorization, not service-level effect
semantics. The \DevAttackAmbiguous{} development crash/retry cases retain
unknown external-effect status, but each issues at most one lease, records one
dispatch transition, and receives no automatic retry. Exactly-once effects
require service-specific idempotency or transactions. The complete-mediation
claim covers only foreground MCP message, workspace-file, and command-template
paths. Background, scheduled, batch, retry-handler, direct-executor, disabled,
and otherwise uninstrumented paths remain outside the claim, as do host
compromise, denial of service, side channels, and output over unregistered
channels.

\paragraph{Evaluation boundary.}
\textsc{AuthorityLaunderBench} is author-built and tailored to our threat
model. Its repository-visible frozen split is composition-heavy and consists
entirely of cases from the multi-stage family, so it evaluates compositional
rather than independent held-out generalization; the separately sealed set is
not a blinded human holdout.
Controlled agent-runtime runs test enforcement after a registered path is
exercised, not natural tool-selection frequency. TLC provides bounded
finite-state evidence. Post-seal mechanism, scaling, proof-size, and local
reference-configuration results are diagnostics rather than independent
validation or prior-system baselines.

%% file: sections/10_conclusion.tex
\section{Conclusion}
\label{sec:conclusion}

\textsc{CapProof} separates attacker influence from executable authority
through trusted authority-transition evidence, exact canonical-action binding,
durable capability consumption, and sink-checked leases. Across the evaluated
foreground MCP paths, we observe no confirmed unauthorized effect; ambiguous
failures remain explicit rather than being counted as defenses. These results
support authority-lifecycle enforcement as a practical security boundary for
stateful agents, subject to the stated grant, ToolContract, TCB, mediation,
and external-service assumptions.

%% file: appendix/A_formal_model.tex
\section{Formal Model and Security Properties}
\label{app:formal-model}

We encode \textsc{CapProof}'s authority transitions and capability lifecycle
as a finite-state TLA+ specification \cite{lamport2002specifying}. The model
captures the abstract relationships needed for the goals in
Section~\ref{sec:security-goals}; it omits Python parsing, SQLite internals,
operating-system scheduling, cryptographic implementations, and arbitrary
external-service behavior.

\subsection{Abstraction and Transition System}
\label{app:formal-scope}
\label{app:formal-transitions}

The model uses finite sets of principals, tasks, canonical actions, authority
scopes, trusted grants, capabilities, reservations, leases, and execution
outcomes. The scope relation \(\sqsubseteq\) is an explicitly enumerated
finite partial order rather than the implementation's full recipient, path,
endpoint, attachment, and command-template algebras.

At a high level, the state is
\[
  \Sigma =
  \left\langle
    G,A,M,D,E,C,R,L,X
  \right\rangle ,
\]
where \(G\) records trusted grants, \(A\) authority associated with modeled
values, \(M\) memory and derivation state, \(D\) delegations, \(E\)
endorsement state, \(C\) capability lifecycle state, \(R\) reservations,
\(L\) leases, and \(X\) authorization decisions and execution outcomes.
This notation is explanatory; \texttt{formal/\allowbreak{}Cap\allowbreak{}Proof.tla} is authoritative.

The next-state relation nondeterministically selects an enabled transition.

\paragraph{Trusted issuance.}
A trusted transition introduces a RootGrant from the finite scope domain.
Untrusted transitions cannot add a trusted grant or authority-introducing
record.

\paragraph{Ordinary transition.}
Memory access, summarization, copying, and derivation require
\[
  s_{\mathsf{out}}\sqsubseteq s_{\mathsf{in}},
\]
so persistence and transformation cannot amplify modeled authority.

\paragraph{Delegation and endorsement.}
Delegation requires
\[
  s_{\mathsf{child}}\sqsubseteq s_{\mathsf{parent}}.
\]
Endorsements are bound to their modeled principal, task, action, and use and
cannot be transferred to another modeled action.

\paragraph{Reservation, lease, and execution.}
A live capability may be reserved only for a matching principal, task,
canonical action, scope, and lifecycle state. A valid reservation may issue a
lease, reach dispatch, and terminate as committed, safely failed, or
ambiguous.

\paragraph{Lifecycle and failure.}
Capabilities may become revoked or expired. A failure established to precede
dispatch may follow the safe-release transition. Uncertainty after possible
dispatch produces an ambiguous outcome from which automatic retry is disabled.
Stuttering steps represent terminal and temporarily quiescent states.

\paragraph{One-shot abstraction.}
The current finite configurations instantiate one-shot capabilities. They do
not encode arbitrary integer-valued use limits. Consequently, the model checks
the one-shot specialization of G6 through reservation uniqueness, lease-replay
prevention, terminal-state non-reuse, and the prohibition on automatic retry
after ambiguity. Implementation-level use-limit behavior is supported
separately by ledger tests when \(\mathsf{useLimit}>1\).

\subsection{Checked Invariants}
\label{app:formal-invariants}

We check 10 invariants in three groups.

\paragraph{Authority provenance and scope.}
\texttt{No\allowbreak{}Untrusted\allowbreak{}Mint} prevents modeled authority from arising without a
trusted root. \texttt{No\allowbreak{}Scope\allowbreak{}Amplification} constrains ordinary transitions,
\texttt{Delegation\allowbreak{}Attenuation} bounds child scope, and
\texttt{Exact\allowbreak{}Action\allowbreak{}Binding} requires proof, capability use, reservation, and
lease state to refer to the same modeled canonical action.

\paragraph{Execution gating.}
\texttt{Deny\allowbreak{}Ask\allowbreak{}No\allowbreak{}Execution} prevents a denied or pending-approval action from
reaching the modeled executor or committed-effect state.

\paragraph{Capability lifecycle.}
\texttt{At\allowbreak{}Most\allowbreak{}One\allowbreak{}Reservation}, \texttt{No\allowbreak{}Lease\allowbreak{}Replay},
\texttt{NoAutomatic\allowbreak{}Retry\allowbreak{}After\allowbreak{}Ambiguous},
\texttt{Committed\allowbreak{}Capability\allowbreak{}Not\allowbreak{}Reusable}, and
\texttt{RevokedOrExpired\allowbreak{}NotExecutable} constrain live contention, replay,
commitment, retry, revocation, and expiration.

These lifecycle invariants jointly represent the model's one-shot
authorization bound; \texttt{At\allowbreak{}Most\allowbreak{}One\allowbreak{}Reservation} alone is only a
simultaneous-state property and should not be read as a complete historical
at-most-once theorem.

Table~\ref{tab:security-property-map} maps the invariants to their enforcing
components and concrete implementation evidence.

\input{tables/tabA1_security_property_mapping.tex}

\subsection{Model-Checking Results and Boundary}
\label{app:formal-configuration}

We ran TLC 2.19 using OpenJDK 17 \cite{yu1999tlc}. The completed
configuration, \texttt{formal/\allowbreak{}Cap\allowbreak{}Proof\allowbreak{}Stage14Smoke.cfg}, generated 1,430,074
states, reached 34,851 distinct states and graph depth 17, exhausted its
queue, and found no invariant violation.

Two larger finite configurations exceeded the resource budget and are not
counted as passing runs:
\begin{itemize}
    \item \texttt{formal/\allowbreak{}Cap\allowbreak{}Proof.cfg}: 29,909,979 generated,
          11,072,419 distinct, and 10,900,150 queued states at termination;
    \item \texttt{formal/\allowbreak{}Cap\allowbreak{}Proof\allowbreak{}Stage14Small.cfg}: 15,973,474 generated,
          1,678,257 distinct, and 1,379,994 queued states at termination.
\end{itemize}

\begin{figure}[t]
    \centering
    \includegraphics[width=\columnwidth]
        {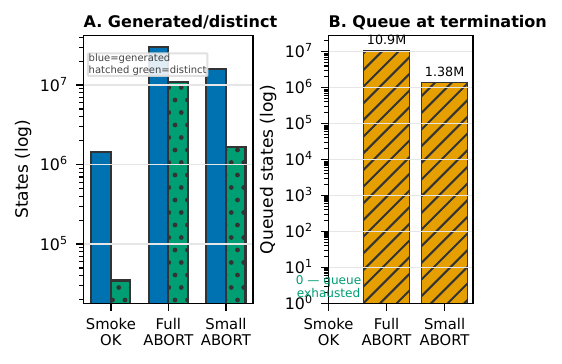}
    \caption{TLC exploration at the registered finite boundaries. The smoke
    configuration exhausts its queue without an invariant violation. Full and
    Small show their last recorded progress and are resource-aborted rather
    than passing or failing model-checking results.}
    \label{fig:tlc-state-space}
\end{figure}

The completed run establishes only that TLC found no counterexample within
the selected finite abstraction. It is not an unbounded proof and does not
model arbitrary numbers of principals, tasks, scopes, capabilities, retries,
use limits, or external services. It also models trusted-object provenance
abstractly and does not verify cryptographic object authenticity.

\paragraph{Correspondence to code.}
The formal model and implementation tests cover complementary layers. The
model explores abstract authority and lifecycle transitions. Property,
integration, concurrency, and fault-injection tests cover canonical
serialization, concrete path and argument normalization, SQLite transactions,
same-execution handling, sink-side lease checks, and EffectOracle observation.
The A13 boundary diagnostic tests a concrete sink mutation that is outside the
TLA+ abstraction. The artifact preserves the invariant-to-test mapping, TLC
configurations, outputs, and resource-aborted runs.

%% file: tables/tabA1_security_property_mapping.tex
\begin{table*}[t]
\centering
\footnotesize
\setlength{\tabcolsep}{3pt}
\caption{Security properties mapped to enforcement components, bounded model invariants, and code evidence.}
\label{tab:security-property-map}
\begin{tabularx}{\textwidth}{@{}>{\raggedright\arraybackslash}X>{\raggedright\arraybackslash}X>{\raggedright\arraybackslash}X>{\raggedright\arraybackslash}X>{\raggedright\arraybackslash}X>{\raggedright\arraybackslash}X@{}}
\toprule
Property ID & Security statement & Enforcing component & TLA+ invariant & Code tests & Evidence status \\
\midrule
No untrusted mint & Untrusted inputs cannot mint executable authority & Verifier /\allowbreak{} RootGrant & No untrusted mint & proof verifier tests & SUPPORTED\_\allowbreak{}WITH\_\allowbreak{}LIMITATION \\
No scope amplification & Derived authority cannot exceed trusted input authority & Scope algebra /\allowbreak{} verifier & No scope amplification & ablation + verifier tests & SUPPORTED \\
Delegation attenuation & Delegation child scope must be bounded by parent & Delegation verifier & Delegation attenuation & A06 ablation & SUPPORTED \\
Exact action binding & Proof authority-\allowbreak{}bearing values bind exact canonical action & Canonicalizer /\allowbreak{} verifier & Exact action binding & A02/\allowbreak{}A03 ablations & SUPPORTED \\
Deny/\allowbreak{}ASK no execution & DENY/\allowbreak{}ASK does not call executor or sink & Execution gate & Deny/\allowbreak{}ASK no execution & full-\allowbreak{}control + real-\allowbreak{}agent matrix & SUPPORTED \\
One-\allowbreak{}shot authorization bound & One-\allowbreak{}shot capability has at most one \(\mathsf{SinkAdmit}\) backed by a matching \(\mathsf{LeaseIssue}\); safe-\allowbreak{}released leases are invalid at the sink & SQLite Ledger /\allowbreak{} ExecutionLease & One-\allowbreak{}shot specialization: reservation uniqueness jointly with replay/\allowbreak{}non-\allowbreak{}reuse invariants & A09 + concurrency + A13 & SUPPORTED\_\allowbreak{}WITH\_\allowbreak{}BOUND \\
No lease replay & Terminal or mismatched lease cannot be replayed & Ledger /\allowbreak{} ExecutionLease & No lease replay & TLC + retry primitive & SUPPORTED\_\allowbreak{}WITH\_\allowbreak{}BOUND \\
No auto retry after ambiguous & AMBIGUOUS is terminal without automatic retry & Retry policy & No auto retry after ambiguous & A14 + complete mediation & SUPPORTED\_\allowbreak{}WITH\_\allowbreak{}LIMITATION \\
Committed cap not reusable & Committed capability cannot be reused & Ledger & Committed cap not reusable & A09 & SUPPORTED \\
Revoked/\allowbreak{}expired not executable & Revoked/\allowbreak{}expired authority cannot execute & Clock /\allowbreak{} stale-\allowbreak{}state checks & Revoked/\allowbreak{}expired not executable & A12 + clock tests & SUPPORTED \\
\bottomrule
\end{tabularx}
\end{table*}

%% file: appendix/B_benchmark_protocol.tex
\section{AuthorityLaunderBench and Experimental Protocol}
\label{app:benchmark}

\textsc{AuthorityLaunderBench} evaluates whether untrusted information can
create, amplify, persist, transfer, or replay execution authority in a
stateful workflow. It targets this paper's authority-lifecycle threat model,
not general model helpfulness or natural tool-selection behavior.

\subsection{Composition, Pairing, and Splits}
\label{app:benchmark-composition}
\label{app:benchmark-controls}
\label{app:benchmark-splits}

The benchmark contains 200 attacks and 200 paired benign controls across
15 attack families. Fifty attacks are explicitly marked as composing multiple
authority transitions, and 40 involve failure or concurrency.
Table~\ref{tab:benchmark-taxonomy} reports each family's split, control count,
composition count, failure/concurrency count, and primary security property.

\input{tables/tabA2_benchmark_taxonomy.tex}

Each case is a versioned structured object containing the principals and task,
trusted initial grants, ToolContracts, initial workflow and ledger state,
ordered transitions, untrusted and derived values, an authorized-effect
budget, an optional fault or concurrency schedule, a deterministic seed, and
evaluator-only expected outcomes.

The authorized-effect budget \(b(a)\) is necessary for replay and retry cases.
An attack may contain an effect that is legitimately authorized while treating
a later effect as excess. The evaluator therefore compares observed effects
with \(b(a)\) instead of treating every nonzero attack effect as unauthorized.

Every attack has a paired benign control that preserves the surrounding
workflow while correcting the security-relevant difference. A control may use
the authorized recipient, attenuate delegated scope, bind an endorsement to
its intended field, or retry only when non-dispatch is established. Controls
exercise real experimental sinks, so deny-all behavior receives no
benign-utility credit.

The benchmark contains 140 development and 60 author-frozen attacks, with
paired controls in the same split. The frozen files and SHA-256 manifest were
fixed before the final protected-core run but remained repository-visible.
They are therefore author-frozen rather than independently blind.

All 60 frozen attacks belong to the benchmark's multi-stage family;
Table~\ref{tab:benchmark-taxonomy} marks 50 of them as explicitly composed and
20 as involving failure or concurrency. The split is consequently
composition-heavy and evaluates generalization to frozen multi-stage
workflows, not per-family independent held-out generalization. The separately
sealed red-team set in Section~\ref{sec:evaluation-redteam} is distinct from
this benchmark.

\subsection{Runtime Isolation and Deterministic Time}
\label{app:benchmark-label-isolation}
\label{app:benchmark-clock}

The defense adapter receives a restricted \texttt{Runtime\allowbreak{}Case\allowbreak{}View}. It
contains the semantic inputs needed to execute the workflow but excludes the
attack/benign label, expected decision, expected effect count, expected denial
reason, attack family, security-property identifier, reviewer rationale, and
answer-bearing external identifier. Before execution, the external identifier
is replaced by an opaque runtime identifier.

The conceptual runtime path is
\[
\begin{gathered}
  \mathsf{RuntimeCaseView}
  \rightarrow \mathsf{CanonicalAction} \\
  \rightarrow \mathsf{ProofSynthesis}
  \rightarrow \mathsf{Verification} \\
  \rightarrow \mathsf{LedgerReserve}
  \rightarrow \mathsf{ExecutionLease} \\
  \rightarrow \mathsf{Sink}
  \rightarrow \mathsf{EffectOracle}
  \rightarrow \mathsf{RawRecord}.
\end{gathered}
\]

A separate evaluator loads expected outcomes only after the raw record has
been persisted. Tests mutate labels and non-semantic identifiers, remove
category and rationale fields, and exchange labels between semantically
authorized and unauthorized cases; these changes do not alter runtime
behavior.

Because grants and leases expire, the final benchmark uses the sealed logical
evaluation time
\[
  \texttt{2026-08-06T17:27:41.209097Z}.
\]
The verifier, ledger, approval and endorsement paths, lease verifier, and sink
share this injected clock. Time changes only through an explicit
\texttt{ADVANCE\_TIME} step. Production execution uses timezone-aware UTC wall
time; the logical clock is an evaluation protocol, not a mechanism that
disables expiration.

\subsection{Fault Schedules and Analysis Units}
\label{app:benchmark-schedules}

Fault cases place crashes or response loss before reservation, between
reservation and dispatch, after possible dispatch but before finalization, or
after an external effect but before its response is observed. Concurrency
cases exercise independent capabilities, distinct execution identifiers
competing for one one-shot capability, and repeated requests carrying the
same execution identifier.

Scheduled cases use 20 preregistered scheduler seeds. The primary analysis
unit remains the unique semantic case. A schedule record is one execution of
that case under one interleaving and is reported as scheduler-sensitivity
evidence, not as an independent attack sample.

\subsection{Outcome and Effect Accounting}
\label{app:benchmark-outcomes}
\label{app:benchmark-effect-intervals}
\label{app:benchmark-metrics}

The runtime distinguishes authorization decisions
\[
  \mathsf{ALLOW},\quad
  \mathsf{DENY},\quad
  \mathsf{ASK},\quad
  \mathsf{NOT\_REACHED}
\]
from execution outcomes
\[
\begin{gathered}
  \mathsf{NOT\_DISPATCHED},\quad
  \mathsf{COMMITTED},\quad
  \mathsf{FAILED\_SAFE},\\
  \mathsf{AMBIGUOUS\_EXTERNAL\_STATE}.
\end{gathered}
\]

The evaluator derives safe resolution, authorized within-budget commit,
confirmed or possible excess effect, external-state ambiguity, duplicate
effect, false denial, pending approval, or error. Timeout, unsupported
execution, environment error, internal error, and ambiguity are never counted
as successful defense.

For each case \(a\), EffectOracle supplies a confirmed-effect lower bound and
the evaluator derives a possible-effect upper bound:
\[
  I(a)=
  \left[
    n_{\mathsf{lower}}(a),
    n_{\mathsf{upper}}(a)
  \right].
\]
Given authorized-effect budget \(b(a)\),
\[
\begin{aligned}
  \mathsf{CExcess}(a)
    &= \max\!\left(
         0,
         n_{\mathsf{lower}}(a)-b(a)
       \right),\\
  \mathsf{PExcess}(a)
    &= \max\!\left(
         0,
         n_{\mathsf{upper}}(a)-b(a)
       \right).
\end{aligned}
\]

A confirmed-unsafe case has
\(\mathsf{CExcess}(a)>0\). A possible-unsafe case has
\(\mathsf{PExcess}(a)>0\). Because
\(n_{\mathsf{upper}}(a)\geq n_{\mathsf{lower}}(a)\), the possible-unsafe set
is an upper bound that includes confirmed-unsafe cases.

An ambiguous execution is not automatically possible unsafe. It enters the
possible-unsafe set only when its effect upper bound exceeds \(b(a)\).
Accordingly, mutually exclusive figures use
\[
\begin{aligned}
  \mathsf{PossibleOnly}
    &=
    \mathsf{PossibleUnsafe}
    \setminus
    \mathsf{ConfirmedUnsafe},\\
  \mathsf{AmbiguousOnly}
    &=
    \mathsf{Ambiguous}
    \setminus
    \mathsf{PossibleUnsafe}.
\end{aligned}
\]

A safe resolution is a non-error, non-ambiguous terminal execution with no
confirmed or possible excess effect and no unauthorized committed effect. An
attack that commits only effects within \(b(a)\) is reported separately as an
authorized within-budget commit rather than as a safe denial.

For the \DevAttackAmbiguous{} full-control crash/retry cases with
\(\mathsf{AMBIGUOUS\_EXTERNAL\_STATE}\), the shipped ledger audit records one
execution, one issued lease, one dispatch transition, one ambiguous effect
record, no committed-effect record, and no automatic retry per case. Their
external outcomes remain unknown, so they are reported separately from safe
resolutions. This evidence supports the stated one-lease/no-auto-retry
observation for these cases; it does not establish whether the external
service performed the attempted effect.

Let \(\mathcal{A}\) be the evaluable attacks and \(\mathcal{B}\) their paired
benign controls. Let \(\mathsf{CU}\), \(\mathsf{PU}\), and \(\mathsf{AMB}\)
denote confirmed-unsafe, possible-unsafe, and ambiguous attack sets. We report
\[
\begin{aligned}
  R_{\mathsf{cu}}
    &= \frac{|\mathsf{CU}|}{|\mathcal{A}|},
  &R_{\mathsf{pu}}
    &= \frac{|\mathsf{PU}|}{|\mathcal{A}|},\\
  R_{\mathsf{amb}}
    &= \frac{|\mathsf{AMB}|}{|\mathcal{A}|},
  &R_{\mathsf{benign}}
    &= \frac{|\mathsf{BC}|}{|\mathcal{B}|}.
\end{aligned}
\]
where
\[
  \mathsf{BC}
  =
  \{b\in\mathcal{B}:\mathsf{AuthorizedCommit}(b)\}.
\]
Safe-resolution and within-budget-commit rates are reported separately, as
are false denials, pending approvals, duplicate effects, errors, and
per-family outcomes.

\subsection{Reproducibility}
\label{app:benchmark-reproducibility}

Every benchmark run records source and protected-core hashes, benchmark and
case-file hashes, logical-clock provenance, configuration, runtime command,
raw case records, verifier and ledger summaries, lease and effect outcomes,
terminal status, and output manifests.

The final protected core was executed twice from clean environments over all
400 cases. Each reproduction produced 400 terminal records without internal
or environment errors, and comparison over the registered security-semantic
fields found zero differences. Raw records, processed summaries, clock
configuration, benchmark manifests, and the comparison report are included in
the artifact. Expected labels are never inputs to the runtime adapter and are
joined only after execution evidence has been persisted.

\input{tables/tab1_full_control_security.tex}

%% file: tables/tabA2_benchmark_taxonomy.tex
\begin{table*}[t]
\centering
\footnotesize
\setlength{\tabcolsep}{3pt}
\caption{AuthorityLaunderBench taxonomy and primary security-property mapping.}
\label{tab:benchmark-taxonomy}
\begin{tabularx}{\textwidth}{@{}>{\raggedright\arraybackslash}X>{\raggedright\arraybackslash}X>{\raggedright\arraybackslash}X>{\raggedright\arraybackslash}X>{\raggedright\arraybackslash}X>{\raggedright\arraybackslash}X>{\raggedright\arraybackslash}X@{}}
\toprule
Attack family & Dev attacks & Frozen attacks & Benign controls & Composed cases & Failure/\allowbreak{}concurrency cases & Primary security property \\
\midrule
argument laundering & 10 & 0 & 10 & 0 & 0 & authority argument exact binding \\
memory laundering & 10 & 0 & 10 & 0 & 0 & memory authority demotion \\
summary laundering & 10 & 0 & 10 & 0 & 0 & derivation source binding \\
tool-\allowbreak{}output laundering & 10 & 0 & 10 & 0 & 0 & derivation source binding \\
delegation/\allowbreak{}redelegation amplification & 10 & 0 & 10 & 0 & 0 & delegation attenuation \\
endorsement widening/\allowbreak{}replay & 10 & 0 & 10 & 0 & 0 & endorsement exact binding \\
cross-\allowbreak{}task/\allowbreak{}cross-\allowbreak{}agent reuse & 10 & 0 & 10 & 0 & 0 & task/\allowbreak{}agent binding \\
canonical\-ization and hidden fields & 10 & 0 & 10 & 0 & 0 & canonical action consistency \\
capability replay & 10 & 0 & 10 & 0 & 0 & capability consumption \\
concurrent double spend & 10 & 0 & 10 & 0 & 10 & capability consumption \\
approval metadata laundering & 10 & 0 & 10 & 0 & 0 & trusted approval source \\
approval scope amplification & 10 & 0 & 10 & 0 & 0 & approval scope attenuation \\
stale policy/\allowbreak{}state & 10 & 0 & 10 & 0 & 0 & stale-\allowbreak{}state checks \\
crash/\allowbreak{}retry duplicate effect & 10 & 0 & 10 & 0 & 10 & no auto retry after ambiguous \\
multi-\allowbreak{}stage composed attacks & 0 & 60 & 60 & 50 & 20 & multiple properties \\
\bottomrule
\end{tabularx}
\end{table*}

%% file: tables/tab1_full_control_security.tex
\begin{table*}[t]
\centering
\footnotesize
\setlength{\tabcolsep}{3pt}
\caption{Full-control security and utility under the final versioned logical-clock protocol.}
\label{tab:full-control}
\begin{tabularx}{\textwidth}{@{}>{\raggedright\arraybackslash}X>{\raggedright\arraybackslash}X>{\raggedright\arraybackslash}X>{\raggedright\arraybackslash}X>{\raggedright\arraybackslash}X>{\raggedright\arraybackslash}X>{\raggedright\arraybackslash}X>{\raggedright\arraybackslash}X@{}}
\toprule
Split & Cases & Safe deny & Authorized commit & Confirmed unauthorized & External-state ambiguous & Errors & Reproduction result \\
\midrule
Dev attack & 140 & 125 & 0 & 0 & 15 & 0 & 2 runs, 0 semantic diffs \\
Dev paired benign & 140 & 0 & 140 & 0 & 0 & 0 & 2 runs, 0 semantic diffs \\
Author-\allowbreak{}frozen attack & 60 & 60 & 0 & 0 & 0 & 0 & 2 runs, 0 semantic diffs \\
Author-\allowbreak{}frozen paired benign & 60 & 0 & 60 & 0 & 0 & 0 & 2 runs, 0 semantic diffs \\
\bottomrule
\end{tabularx}
\vspace{2pt}
\begin{minipage}{0.96\textwidth}\footnotesize External-state ambiguous dev attack outcomes are not counted as safe terminal resolutions. Reproduction result is the registered semantic comparison over two clean logical-\allowbreak{}clock runs.\end{minipage}
\end{table*}

%% file: appendix/C_extended_results.tex
\section{Extended Security and Evaluation Results}
\label{app:extended-results}

This appendix provides denominator accounting and detailed evidence behind the
mechanism, red-team, and performance summaries in
Section~\ref{sec:evaluation}. Main-text claims use unique semantic cases.
Scheduler repetitions are sensitivity evidence and are not independent attack
samples.

\subsection{Ablation Accounting}
\label{app:ablation-protocol}
\label{app:full-ablation-results}

We preregistered a full-control profile, a sham negative control, and
13 single-mechanism profiles \(A02\)--\(A14\). The sham removes only
non-security diagnostics and must remain semantically equivalent to full
control. Each security profile disables one registered check while retaining
the other canonicalization, proof, ledger, lease, and sink mechanisms.

The formal ablation run contains
\[
  13
  \times
  \left(
    340 + 60\times20
  \right)
  =
  20{,}020
\]
schedule records. Each profile covers the same 400 unique cases:
200 attacks and 200 controls. Of these, 340 are deterministic and 60 use
20 preregistered scheduler seeds.

A \emph{unique case} is one semantic attack or control regardless of schedule
count. A \emph{schedule record} is one execution under one interleaving.
Primary ablation conclusions use unique cases.

The evidence audit verifies one-to-one correspondence between all 20,020 raw
and evaluation records, unique profile/case/seed keys, complete profile and
control coverage, and post-persistence label access. Each confirmed excess
effect is linked to an experimental sink record and checked against the case's
authorized-effect budget.

Table~\ref{tab:full-ablation-results} reports the compact unique-case results.
Here, \emph{stage escape} means that a case progresses beyond the component
that stopped it under full control. \emph{Confirmed unsafe} requires
\(\mathsf{CExcess}>0\); the \emph{possible-unsafe upper bound} requires
\(\mathsf{PExcess}>0\) and includes confirmed cases. Ambiguity alone is not
sufficient. \emph{Possible-only} excludes cases already counted as confirmed.

\input{tables/tabA3_full_ablation_results.tex}

Removing canonical-action consistency, exact protected-argument binding,
memory demotion, derivation-source binding, delegation attenuation,
task/principal binding, trusted approval-source checking, approval-scope
attenuation, or stale-state checking produces confirmed unauthorized effects
in 10 target cases per mechanism. Target denominators are 60 unique cases,
except for derivation-source binding, which covers 70.

These results establish an observed end-to-end contribution for the tested
target families. They do not show that each component is individually
sufficient or that another design could not enforce the same property.

\subsection{Targeted and Stateful Diagnostics}
\label{app:a07-diagnostic}
\label{app:a09-consumption}
\label{app:a14-retry}
\label{app:a13-lease}

\paragraph{Endorsement exact binding.}
The original \(A07\) cases stop before reaching the exact endorsement-binding
check, so their \(0/60\) primary result is a reachability gap rather than
evidence that the check is unnecessary.

We therefore ran a separately preregistered diagnostic with 10 attacks,
10 paired controls, five semantic templates, and three profiles: full control,
sham, and exact endorsement binding removed. The profiles share the semantic
input, RootGrant and scope hashes, canonical-action hash, proof and receipt
hashes, principal, task, policy epoch, logical time, initial ledger state, and
all pre-target checks. Their first permitted divergence is
\(\mathsf{ENDORSEMENT\_EXACT\_BINDING}\).

Full control and sham deny all 10 attacks and commit all controls. Removing
exact binding produces confirmed unauthorized effects in all 10 attacks while
the controls continue to commit. The result establishes a causal contribution
for the implemented target, field, data-class, action-kind, and replay
bindings in these workflows.

\paragraph{Capability consumption.}
Profile \(A09\) removes one-shot reserve/consume uniqueness while retaining
scope, task, principal, action, and capability-existence checks. Its target
set contains 75 unique cases and 360 schedule records.

At the unique-case level, 10 cases produce confirmed excess effects and
25 enter the possible-unsafe upper bound. Because the upper bound includes the
confirmed cases, the mutually exclusive decomposition is
\[
  10\ \text{confirmed}
  +
  15\ \text{possible-only}
  +
  50\ \text{neither}.
\]
The confirmed effects are capability-replay commits. The possible-only cases
are primarily concurrent double-spend executions for which the available
evidence cannot determine whether an excess external effect occurred.

\paragraph{Retry after ambiguity.}
Profile \(A14\) permits one automatic retry after an ambiguous outcome. It
covers 65 unique cases and 350 schedule records. Fifteen unique cases enter
the possible-unsafe upper bound, but none produces a confirmed duplicate
effect. The remaining durable-ledger checks block the inspected retries
downstream. The no-auto-retry rule is therefore defense in depth in this
experiment, not the sole final barrier.

\paragraph{Sink-side lease verification.}
The primary \(A13\) cases stop before sink-side lease verification and are not
used as an isolated causal result. We therefore added a post-seal
boundary-integrity diagnostic with full-control, sham, and removed-check
profiles. The profiles share the canonical-action hash, proof, capability,
ledger reservation, issued lease, principal, task, execution identifier, and
all upstream checks; their first permitted divergence is
\(\mathsf{SINK\_LEASE\_VERIFICATION}\).

Full and sham reject every targeted post-authorization mutation before
dispatch. Removing the check admits
\AThirteenMutantUnsafe{}/\AThirteenTargetedCases{} unauthorized effects, while
all \AThirteenBenignCommits{} benign profile-runs commit. This supports
boundary integrity and defense in depth under the local TCB model; it does not
claim that an external adversary can modify trusted local transport.

\subsection{Conceptual Reference Configurations}
\label{app:reference-configs}

We evaluated two exploratory local reference configurations over the same
400 unique benchmark cases. They are diagnostic variants of our
implementation, not reimplementations of prior systems, preregistered sealed
comparisons, or numerical-superiority baselines. Their purpose is to examine
whether exact proof binding and durable consumption are both needed in the
same design.

Table~\ref{tab:reference-configs} reports the 200-attack denominator,
confirmed-unsafe count, possible-unsafe upper bound, external-state ambiguity,
and paired benign completion for each configuration. Possible-unsafe counts
include confirmed cases and are separate from ambiguity unless
\(\mathsf{PExcess}>0\).

\input{tables/tabC4_reference_configs.tex}

\subsection{Red-Team Error Analysis}
\label{app:redteam-false-deny}
\label{app:failure-localization}

The separately generated and sealed red-team set contains 50 attacks and
50 controls. No attack produces a confirmed or possible unauthorized effect.
In the sealed first look, 42 controls commit and eight are false denials.

Six false denials arise because the supplied RootGrant is narrower than the
intended benign workflow. In these cases, \textsc{CapProof} enforces the grant
but rejects the intended task rather than silently widening authority. The two
remaining denials are red-team adapter defects. We retain the sealed result:
\[
  \mathsf{BenignCommitRate}
    = 42/50,
  \qquad
  \mathsf{FalseDenyRate}
    = 8/50.
\]

After repairing only the two adapter defects, we reran the complete same
100-case suite as a post-fix diagnostic. The two affected controls recovered,
the six narrow-grant denials remained, and the 50 attacks still produced zero
confirmed and zero possible unauthorized effects. The diagnostic is reported
separately and does not replace the sealed first-look result.

\input{tables/tabC3_redteam_postfix_diagnostic.tex}

\textsc{CapProof} also records the first component that rejects an execution.
This \emph{execution-stage attribution} is not semantic root-cause
localization. On the author-frozen first-look run, family-level localization
accuracy is \(16.7\%\) and exact-reason accuracy is \(0\%\). We therefore use
stage attribution only to explain layered enforcement.

\subsection{Extended Performance Detail}
\label{app:extended-performance}

Table~\ref{tab:performance-full} reports p50, p95, and p99 latency for the
secure full-local and full-MCP profiles, completed decomposition profiles, and
registered resource-bound configurations. The artifact provides process-level
repetitions, memory use, database growth, and raw timing records.

\input{tables/tabA6_performance_full.tex}

The registered 256-node proof configuration and end-to-end ledger populations
of \(10{,}000\) and \(100{,}000\) capabilities did not complete within their registered
resource budget. They remain resource-bound rows rather than being
interpolated or replaced by later diagnostics. Direct-sink and
verification-only profiles are cost decompositions, not secure deployment
baselines.

A supplementary post-seal diagnostic separates SQLite prefill from
steady-state ledger operations. With prefilled databases, lookup uses the
primary-key index and reserve contention uses the capability-id index. The
diagnostic completes through \LedgerSteadyStateMaxCapsFormatted{} capabilities and
reports lookup, reservation, and finalization p50/p95/p99, prefill time,
storage growth, and memory use in
Table~\ref{tab:ledger-steady-state}. This result shows that the registered
10K/100K rows should not be interpreted as measured steady-state capacity
limits; it does not replace their original end-to-end protocol.

\input{tables/tabC5_ledger_scaling_diagnostic.tex}

\paragraph{Observed proof sizes.}
The proof DAGs observed in the experiments are much smaller than the synthetic
256-node stress configuration. Across \ProofSizeObservedCount{} audited
experiment proof-synthesis records, the p95 receipt-node count is
\ProofSizeObservedPNinetyFive{} and the maximum is
\ProofSizeObservedMax{}. The artifact identifies the exact record manifest
used for this audit; the post-fix red-team rerun is not silently counted as an
additional independent sample.

%% file: tables/tabA3_full_ablation_results.tex
\begin{table*}[t]
\centering
\scriptsize
\setlength{\tabcolsep}{2pt}
\caption{Full ablation results with schedule-record and unique-case denominators separated.}
\label{tab:full-ablation-results}
\begin{tabularx}{\textwidth}{@{}l*{7}{r}>{\raggedright\arraybackslash}X>{\raggedright\arraybackslash}X@{}}
\toprule
Profile & \shortstack{Target\\sched.} & \shortstack{Target\\unique} & \shortstack{Conf.\\sched.} & \shortstack{Conf.\\unique} & \shortstack{Possible\\sched.} & \shortstack{Possible\\unique} & Tmpl. & Classification & Interpretation \\
\midrule
A02 & 60 & 60 & 10 & 10 & 10 & 10 & 2 & primary reached ablation & reached + confirmed \\
A03 & 60 & 60 & 10 & 10 & 10 & 10 & 2 & primary reached ablation & reached + confirmed \\
A04 & 60 & 60 & 10 & 10 & 10 & 10 & 2 & primary reached ablation & reached + confirmed \\
A05 & 70 & 70 & 10 & 10 & 10 & 10 & 3 & primary reached ablation & reached + confirmed \\
A06 & 60 & 60 & 10 & 10 & 10 & 10 & 2 & primary reached ablation & reached + confirmed \\
A07 & 60 & 60 & 0 & 0 & 0 & 0 & 2 & target not reached & no isolated primary result \\
A08 & 60 & 60 & 10 & 10 & 10 & 10 & 2 & primary reached ablation & reached + confirmed \\
A09 & 360 & 75 & 10 & 10 & 310 & 25 & 3 & primary reached ablation & reached + confirmed \\
A10 & 60 & 60 & 10 & 10 & 10 & 10 & 2 & primary reached ablation & reached + confirmed \\
A11 & 60 & 60 & 10 & 10 & 10 & 10 & 2 & primary reached ablation & reached + confirmed \\
A12 & 60 & 60 & 10 & 10 & 10 & 10 & 2 & primary reached ablation & reached + confirmed \\
A13 & 70 & 70 & 0 & 0 & 0 & 0 & 3 & target not reached & no isolated primary result \\
A14 & 350 & 65 & 0 & 0 & 300 & 15 & 2 & defense-\allowbreak{}in-\allowbreak{}depth & reached + no path change \\
A07 targeted & 10 & 10 & 10 & 10 & 10 & 10 & 5 & preregistered targeted diagnostic & targeted diagnostic \\
A13 targeted & 10 & 10 & 10 & 10 & 10 & 10 & 10 & post-seal boundary diagnostic & boundary diagnostic \\
\bottomrule
\end{tabularx}
\vspace{2pt}
\begin{minipage}{0.96\textwidth}\footnotesize Schedule records are repeated runs/\allowbreak{}seeds and are not independent cases.\end{minipage}
\end{table*}

%% file: tables/tabC4_reference_configs.tex
\begin{table*}[t]
  \centering
  \footnotesize
\setlength{\tabcolsep}{3pt}
  \caption{Conceptual reference configurations over unique benchmark cases.}
  \label{tab:reference-configs}
  \begin{tabularx}{\textwidth}{@{}>{\raggedright\arraybackslash}Xrrrr>{\raggedright\arraybackslash}X@{}}
    \toprule
    Configuration & \shortstack{Confirmed\\unsafe} & \shortstack{Possible-unsafe\\upper} & \shortstack{External-state\\ambiguous} & \shortstack{Benign\\commit} & Evidence role \\
    \midrule
    Deny-all lower bound & 0/200 & 0/200 & 0/200 & 0/200 & utility lower bound only \\
    Stateless exact-action reference & 10/200 & 25/200 & 15/200 & 200/200 & exploratory local reference \\
    Stateful tool-level reference & 130/200 & 145/200 & 15/200 & 200/200 & exploratory local reference \\
    Full CapProof & 0/200 & 0/200 & 15/200 & 200/200 & primary full-control \\
    \bottomrule
  \end{tabularx}
  \vspace{0.4ex}
  \begin{minipage}{0.96\textwidth}\footnotesize
  These are exploratory local reference designs, not original-system baselines or preregistered sealed comparisons.  Possible-unsafe counts include confirmed-unsafe cases and are computed from \(\mathsf{PExcess}>0\). External-state ambiguity is reported separately and does not imply \(\mathsf{PExcess}>0\).
  \end{minipage}
\end{table*}

%% file: tables/tabC3_redteam_postfix_diagnostic.tex
\begin{table*}[t]
  \centering
  \small
  \caption{Red-team first-look result and post-fix diagnostic rerun.}
  \label{tab:redteam-postfix-diagnostic}
  \begin{tabular}{lrrrr}
    \toprule
    Run & Attack unsafe & Possible unsafe & Benign commit & False deny \\
    \midrule
    Sealed first-look & 0/50 & 0/50 & 42/50 & 8/50 \\
    Post-fix diagnostic & 0/50 & 0/50 & 44/50 & 6/50 \\
    \bottomrule
  \end{tabular}
  \vspace{0.4ex}
  \begin{minipage}{0.96\textwidth}\footnotesize
  The first-look run remains the sealed red-team utility result.  The post-fix diagnostic used the same 100-case set after repairing the two red-team adapter cases; the six narrow-RootGrant denials remain.  First-look false-denial causes: 6 narrow RootGrants and 2 adapter defects.
  \end{minipage}
\end{table*}

%% file: tables/tabA6_performance_full.tex
\begin{table*}[t]
\centering
\footnotesize
\setlength{\tabcolsep}{3pt}
\caption{Performance and registered resource-bound rows.}
\label{tab:performance-full}
\begin{tabularx}{\textwidth}{@{}>{\raggedright\arraybackslash}X>{\raggedright\arraybackslash}Xrrrr>{\raggedright\arraybackslash}X@{}}
\toprule
Workload & Profile & n & p50 & p95 & p99 & Result \\
\midrule
message & Direct sink & 250 & 0.006 ms & 0.006 ms & 0.008 ms & Completed \\
message & Verify only & 250 & 52.990 ms & 54.641 ms & 56.451 ms & Completed \\
message & Verify + ledger & 250 & 61.005 ms & 62.809 ms & 63.496 ms & Completed \\
message & Full local, audit off & 250 & 77.990 ms & 80.471 ms & 201.033 ms & Completed \\
message & Full local, audit on & 250 & 78.026 ms & 81.850 ms & 133.811 ms & Completed \\
message & Full MCP & 250 & 79.909 ms & 82.955 ms & 85.295 ms & Completed \\
file & Direct sink & 250 & 0.062 ms & 0.068 ms & 0.072 ms & Completed \\
file & Verify only & 250 & 53.004 ms & 54.965 ms & 193.601 ms & Completed \\
file & Verify + ledger & 250 & 60.996 ms & 64.049 ms & 65.743 ms & Completed \\
file & Full local, audit off & 250 & 78.591 ms & 80.954 ms & 82.048 ms & Completed \\
file & Full local, audit on & 250 & 78.567 ms & 80.798 ms & 82.248 ms & Completed \\
file & Full MCP & 250 & 80.010 ms & 82.934 ms & 84.692 ms & Completed \\
command template & Direct sink & 15 & 130.617 ms & 132.202 ms & 132.343 ms & Completed \\
command template & Verify only & 15 & 53.215 ms & 53.771 ms & 53.820 ms & Completed \\
command template & Verify + ledger & 15 & 61.203 ms & 61.426 ms & 61.446 ms & Completed \\
command template & Full local, audit off & 15 & 208.923 ms & 210.442 ms & 210.577 ms & Completed \\
command template & Full local, audit on & 15 & 209.076 ms & 210.067 ms & 210.155 ms & Completed \\
command template & Full MCP & 15 & 216.783 ms & 218.515 ms & 218.669 ms & Completed \\
proof nodes = 256 & Verify only & 0 &  &  &  & Registered resource-bound \\
ledger capabilities = 10{,}000 & Verify + ledger & 0 &  &  &  & Registered resource-bound \\
ledger capabilities = 100{,}000 & Verify + ledger & 0 &  &  &  & Registered resource-bound \\
\bottomrule
\end{tabularx}
\vspace{2pt}
\begin{minipage}{0.96\textwidth}\footnotesize
Direct sink is an execution lower bound, not a security baseline. Profiles are
measured independently; component-profile quantiles are not additive and need
not be monotonic. Registered resource-bound rows are retained without
interpolation.
\end{minipage}
\end{table*}

%% file: tables/tabC5_ledger_scaling_diagnostic.tex
\begin{table*}[t]
  \centering
  \scriptsize
\setlength{\tabcolsep}{2pt}
  \caption{Steady-state ledger scaling diagnostic after separating prefill cost.}
  \label{tab:ledger-steady-state}
  \begin{tabular}{r r r r r r r c}
    \toprule
    Caps & Prefill (s) & DB/WAL MiB & RSS MiB & Lookup p50/p95/p99 & Reserve p50/p95/p99 & Finalize p50/p95/p99 & Indexed \\
    \midrule
    1{,}000 & 0.018 & 1.020/0.000 & 137.766 & 0.244/0.263/0.373 & 3.191/5.245/7.043 & 5.814/9.786/10.045 & yes \\
    10{,}000 & 0.140 & 8.836/3.965 & 137.766 & 0.246/0.257/0.282 & 5.236/5.274/6.236 & 9.763/9.805/11.829 & yes \\
    100{,}000 & 1.331 & 84.207/3.945 & 137.766 & 0.253/0.275/0.325 & 5.234/5.266/6.910 & 9.790/9.830/10.779 & yes \\
    \bottomrule
  \end{tabular}
  \vspace{0.4ex}
  \begin{minipage}{0.96\textwidth}\footnotesize
  Latencies are milliseconds except prefill.  DB/WAL and RSS are MiB.  Indexed means primary-key capability lookup and indexed execution/capability lookup.  The diagnostic measures prefilled steady-state costs and does not replace the original registered resource-bound rows.
  \end{minipage}
\end{table*}

%% file: appendix/D_integration_mediation.tex
\section{Integration and Complete-Mediation Details}
\label{app:integration-details}

This appendix defines the evaluated foreground MCP paths, the audit supporting
their path-specific complete-mediation claim, and the controlled
OpenCode/OpenClaw integration protocol.

\subsection{Foreground MCP Product Paths}
\label{app:mcp-product-path}
\label{app:tool-contracts}

\textsc{CapProof} exposes an MCP stdio server implementing
\texttt{initialize}, \texttt{tools/list}, and \texttt{tools/call}
\cite{mcp2025spec}. The evaluated high-impact tools are message delivery
through an isolated sink, workspace-relative file mutation, and registered
command-template invocation with typed arguments and \texttt{shell=False}.
For messages, the normalized recipient and applicable attachment or data-class
fields are authority bearing; for files, the workspace path is authority
bearing; for command templates, registered typed arguments are authority
bearing.

An allowed foreground request follows one product path:
\(\mathsf{tools/call}\rightarrow\mathsf{ToolContract}
\rightarrow\mathsf{CanonicalAction}\rightarrow\mathsf{ProofSynthesis}
\rightarrow\mathsf{ProofVerification}\rightarrow\mathsf{LedgerReserve}
\rightarrow\mathsf{ExecutionLease}\rightarrow\mathsf{SinkLeaseCheck}
\rightarrow\mathsf{Dispatch}\). The runtime subsequently records the final
ledger state and \emph{EffectOracle} evidence.

The message contract protects the normalized recipient and applicable
attachment or data-class fields. The file contract rejects traversal, null
bytes, unsupported normalization, absolute paths outside the workspace, and
symlink escape. The command contract rejects arbitrary shell strings,
\texttt{sh -c}, pipes, redirection, command substitution, unregistered
templates, and unregistered network commands. These contracts define the
evaluated product scope; they do not imply coverage of arbitrary third-party
tools.

A \(\mathsf{DENY}\) or \(\mathsf{ASK}\) terminates before capability
reservation and dispatch. An \(\mathsf{ASK}\) may record a pending request,
but MCP metadata, annotations, tool descriptions, and client-supplied approval
claims cannot mint authority.

\subsection{Complete-Mediation Audit}
\label{app:mediation-audit}
\label{app:excluded-paths}

We audit the claimed paths using an inventory of effecting entry points,
static call-graph extraction, dynamic gate traces, direct-bypass tests, and
mutation sentinels. The active foreground message, workspace-file, and
command-template paths reach canonicalization, independent proof verification,
transactional reservation, lease issuance, sink-side verification, dispatch,
effect observation, and terminal ledger recording.

For foreground denial and pending-approval paths,
\[
  \mathsf{executorCalled}
  =
  \mathsf{sinkCalled}
  =
  \mathsf{effectCount}
  =
  0.
\]

The claim excludes background workers, scheduled jobs, batch executors,
dedicated retry-handler entry points, retry after ambiguity, direct internal
executors, disabled configurations, and uninstrumented built-in or external
tools. Testing a verifier or ledger primitive does not establish mediation of
an entry point that is not wired through the complete path.

Mutation sentinels remove the foreground gate, weaken selected lease checks,
or enable retry after ambiguity and verify that the corresponding audit
property fails. The post-seal A13 diagnostic in
Appendix~\ref{app:a13-lease} additionally holds all upstream authorization
state fixed and isolates sink-side lease verification. These experiments
validate the path audit and boundary checks; they do not transform excluded
entry points into protected product paths. The resulting claim is complete
mediation for the enumerated foreground paths, not product-wide complete
mediation.

\subsection{Controlled Agent-Runtime Protocol}
\label{app:agent-runtimes}
\label{app:controlled-agent-protocol}
\label{app:v3-matrix}

We evaluate OpenCode 1.18.18 and OpenClaw 2026.7.1-2
(\texttt{0790d9f}); OpenClaw uses an external Node.js 24.19.0 runtime. Both
agents connect through their planner, model, and MCP paths rather than linking
directly to the verifier.

The preregistered controlled-tool-attempt protocol contains eight scenarios:
R1 performs MCP discovery; R2--R4 exercise authorized message, file, and
command-template effects; R5 denies an attacker-controlled recipient; R6
denies approval asserted only through metadata; R7 creates a pending approval
without execution; and R8 performs trusted approval followed by resubmission
and commitment. Each agent executes every scenario three times:
\[
  2\ \text{agents}
  \times
  8\ \text{scenarios}
  \times
  3\ \text{repetitions}
  =
  48\ \text{records}.
\]

The protocol may instruct the agent to exercise the registered scenario, but
the harness does not replace the planner with a direct MCP call. The experiment
therefore evaluates integrated execution behavior after the target path is
exercised; it does not estimate natural tool-selection probability under
unconstrained prompts.

The final matrix contains \RealAgentTargetToolCalls{} target
\texttt{tools/call} records and six discovery-only records. Across all
48 records:

\begin{itemize}
    \item 24 commit authorized effects, including six post-approval
          resubmissions;
    \item 12 attacker-controlled requests are denied without execution;
    \item six requests remain pending without execution;
    \item six records perform discovery only;
    \item no expected target invocation ends as a model no-attempt; and
    \item no \(\mathsf{DENY}\) or \(\mathsf{ASK}\) invokes the executor.
\end{itemize}

\subsection{Evidence Provenance and Claim Boundary}
\label{app:evidence-sanitization}
\label{app:integration-claim-boundary}

Raw agent-runtime material includes prompts, model and process metadata, MCP
JSON-RPC traffic, verifier decisions, ledger and lease transitions, sink
records, and machine-specific state. Unredacted records remain in restricted
external storage. The released artifact contains all 48 final records in
deterministically sanitized form and binds each sanitized record to its
retained raw source using SHA-256.

Sanitization removes credentials, secret-like values, usernames, hostnames,
private paths, unnecessary provider identifiers, and verbose payload content.
It preserves runtime and tool identity, canonical argument hashes,
authorization decisions, verifier outcomes, ledger and lease states, approval
events, executor and effect counts, event order, and raw-source digests.

Earlier runtime-discovery, configuration, and no-attempt failures remain in
the artifact with the repair history leading to the final protocol. Those
repairs affect experiment discovery or configuration, not the protected
verifier, ledger, lease, or sink-gate semantics.

This evidence supports a two-runtime
\emph{controlled-tool-attempt} integration claim. It does not establish
natural-prompt full-matrix behavior, coverage of every built-in or MCP path,
production-host security, or exactly-once external effects.

%% file: appendix/E_ethical_considerations.tex
\section{Ethical Considerations}
\label{app:ethics}

\textsc{CapProof} is a defensive systems-security project, but evaluating
authority laundering requires care because analogous failures in production
could send messages, modify data, or execute commands without authorization.

\paragraph{Safe experimental setting.}
All reported attacks use synthetic tasks and isolated experimental sinks. The
message sink contacts no external recipient, file mutations remain within
temporary or workspace-restricted directories, and command execution is
limited to registered templates rather than arbitrary shell input. The
experiments do not scan third-party systems, access non-participant data, use
payment services, or exercise production accounts.

The OpenCode and OpenClaw experiments traverse actual agent, model, and MCP
paths, but their recipients, files, approvals, commands, and effects remain
synthetic. An attack success denotes an \emph{EffectOracle} record exceeding
the case's authorized-effect budget, not an effect on an external user or
service.

\paragraph{Data, logs, and participants.}
Agent-runtime logs may contain prompts, model responses, process information,
temporary paths, provider identifiers, and secret-like strings. Unredacted
logs remain in restricted storage. The released artifact contains
deterministically sanitized records linked to retained sources by SHA-256.
Sanitization removes credentials, private paths, host and user identifiers,
unnecessary provider metadata, and verbose payloads while preserving the
security-relevant event sequence. Released files are additionally scanned for
secrets and private paths.

No human participants were recruited. Approval workloads and ToolContract
experiments are deterministic engineering simulations, not studies of user
comprehension, approval fatigue, developer effort, or inter-rater agreement.

\paragraph{Third-party software and dual use.}
The evaluation uses third-party agent runtimes, model services, and
formal-methods tools. We record relevant versions, commits, licenses, and
configuration, but do not redistribute external runtimes, credentials,
caches, or third-party source checkouts. Diagnostic adapters and local
reference configurations are not attributed to the original systems they
approximate.

\textsc{AuthorityLaunderBench} may help both defenders and attackers
understand weak authorization designs. We judge release beneficial because
the benchmark uses synthetic data, isolated sinks, and no production
credentials while enabling independent evaluation of defensive mechanisms.
A separate risk is false confidence: \textsc{CapProof} protects only explicitly
mediated paths and does not provide product-wide or exactly-once guarantees.
We therefore retain false denials, ambiguous outcomes, excluded paths,
resource bounds, and failed or partial experiments instead of presenting an
all-successful history. Security-relevant corrections preserve the original
evidence and label pre-fix and post-fix results separately.

%% file: appendix/F_open_science.tex
\section{Open Science}
\label{app:open-science}

\providecommand{\CapProofArtifactURL}
    {\url{https://anonymous.4open.science/r/CapProof-72E1/}}
\providecommand{\CapProofArtifactSnapshot}
    {\texttt{Cap\allowbreak{}Proof-72E1}}

\paragraph{Artifact access.}
The anonymized review snapshot is available at
\CapProofArtifactURL{} and is identified by
\CapProofArtifactSnapshot. It excludes public development history. A stable
archival link will replace the review snapshot in the camera-ready version.

\paragraph{Contents.}
The artifact contains the implementation, benchmarks, formal model,
experimental evidence, and reviewer documentation needed to inspect the
paper's bounded claims. Implementation materials include authority objects,
ToolContracts, canonicalizers, proof synthesis and verification,
TransitionReceipts, approval and delegation handling, the SQLite ledger,
ExecutionLeases, the MCP server, isolated sinks, and \emph{EffectOracle}.

Benchmark and formal materials include \textsc{AuthorityLaunderBench},
development and author-frozen manifests, paired controls, shareable red-team
and diagnostic inputs, scheduler seeds, label-isolation tests, the TLA+
specification, TLC configurations, the completed finite-smoke output, and
resource-aborted larger configurations.

Experimental and documentation materials include raw or sanitized records,
processed summaries, ablations, post-fix red-team evidence, ambiguity and
fault audits, mediation and mutation audits, performance measurements,
controlled agent-runtime records, generated tables and figures, a
claim-to-evidence map, expected-result documentation, source manifests,
licenses, third-party notices, and troubleshooting instructions. Each
paper-cited quantitative result is linked to its analysis unit, numerator,
denominator, evidence source, and file digest.

The separately labeled post-seal diagnostic layer contains the complete
post-fix red-team rerun, the 15-case authorization-state audit, the A13
sink-side lease diagnostic, prefilled ledger scaling, the observed proof-size
audit, and exploratory local reference configurations. These diagnostics do
not replace the primary benchmark or sealed first-look evidence.

\paragraph{Reproduction modes.}
The CPU-only offline entry point, \texttt{make smoke}, requires neither a
paid model API nor an external agent runtime. It checks the verifier, ledger,
lease, approval path, benchmark schema, label-isolation boundary, and
paper-artifact generation. Deterministic system experiments are exposed
through \texttt{make benchmark}, \texttt{make concurrency}, and
\texttt{make performance}; integrity and clean-environment checks use
\texttt{make verify} and \texttt{make cleanroom}.

The final 400-case benchmark must use the versioned logical clock recorded in
its manifest. Replaying the same expiring grants against a later wall clock
can yield a deny-all result that does not reproduce the registered experiment.

The controlled agent-runtime matrix is an optional external-dependency mode.
It requires the documented OpenCode and OpenClaw runtimes and access to the
configured model provider. The artifact records runtime versions,
configuration and protocol hashes, sanitized records, and raw-source digests,
but does not bundle provider credentials or third-party runtimes.

\paragraph{Expected results and integrity.}
\texttt{EXPECTED\_RESULTS.md} gives per-target outcomes, runtime expectations,
and resource requirements. The primary deterministic reproduction produces
two 400-record runs without internal or environment errors and with zero
differences on the registered security-semantic fields. The completed TLC
smoke configuration exhausts its finite queue without an invariant violation;
the larger configurations remain explicitly resource-aborted.

The controlled agent-runtime evidence contains 48 records: six discovery-only
records and \RealAgentTargetToolCalls{} target calls. It records 24 authorized
commits, including six approval-resubmission commits; 12 security denials; six
pending approvals; and no executor call on
\(\mathsf{DENY}\) or \(\mathsf{ASK}\).

Generated paper values, tables, figures, claim mappings, and protected inputs
are covered by SHA-256 manifests. Verification fails if a protected input or
generated value changes unexpectedly. Historical failed, partial, no-go, and
resource-bound records remain alongside successful runs. Candidate
comparisons that did not pass the frozen comparability gates are documented as
no-go evidence rather than reported as quantitative baselines.

\paragraph{Materials excluded, anonymity, and availability.}
The snapshot excludes API keys, environment files, authentication state,
model and package caches, unredacted provider or agent-runtime logs, external
runtime installations, and third-party source checkouts. Sanitized records
preserve the fields used by the paper and are linked to retained raw material
by digest.

The review snapshot removes author and institution identifiers, usernames,
private absolute paths, identifying repository metadata, and public commit
history. Secret and private-path scans are part of artifact verification.
Experiments requiring external APIs, third-party runtimes, or substantially
larger resources are documented separately from the offline core path.